\documentclass[11pt]{article}

\usepackage[margin=1in]{geometry}
\usepackage{setspace}

\usepackage{amsmath,amssymb,amsthm}

\usepackage{booktabs}
\usepackage{graphicx}
\usepackage[section]{placeins}
\usepackage{multirow}
\usepackage{array}
\usepackage{longtable}

\usepackage[round]{natbib}

\usepackage{xcolor}
\usepackage[colorlinks=true,linkcolor=blue!60!black,citecolor=blue!60!black,urlcolor=blue!60!black]{hyperref}
\hypersetup{
  pdftitle={A Parametric Bootstrap Sequential Test for Vaccine Efficacy Under Heteroscedastic Null Transformations},
  pdfauthor={Lei Li, Long-Hao Xu, Tim Friede, and Yuexiao Dong}
}

\newtheorem{theorem}{Theorem}

\theoremstyle{definition}
\newtheorem{condition}{Condition}
\theoremstyle{remark}
\newtheorem{remark}{Remark}
\newcounter{algorithm}

\newcommand{\VE}{\mathrm{VE}}
\newcommand{\E}{\mathbb{E}}
\newcommand{\Var}{\mathrm{Var}}
\newcommand{\Cov}{\mathrm{Cov}}
\newcommand{\Prob}{\mathbb{P}}
\newcommand{\Rn}{\mathbb{R}}
\newcommand{\op}{o_p}
\newcommand{\Op}{O_p}
\newcommand{\pconv}{\xrightarrow{p}}
\newcommand{\dconv}{\xrightarrow{d}}

\title{A Parametric Bootstrap Sequential Test
for Vaccine Efficacy Under Heteroscedastic Null Transformations}

\author{
Lei Li\textsuperscript{1}\thanks{Corresponding author. Email: \texttt{lei.li@lunarai.llc}},
Long-Hao Xu\textsuperscript{2},
Tim Friede\textsuperscript{2}, and
Yuexiao Dong\textsuperscript{3}\\[5pt]
\small \textsuperscript{1}LunarAI LLC, Newark, DE 19702, USA\\
\small \textsuperscript{2}Department of Medical Statistics, University Medical Center G\"ottingen,\\
\small G\"ottingen 37073, Germany\\
\small \textsuperscript{3}Department of Statistics, Temple University, Philadelphia, PA 19122, USA
}

\date{}

\begin{document}

\maketitle

\begin{abstract}
Group-sequential trials are the standard framework for evaluating vaccine efficacy, where classical Wald or score $Z$-tests rely on large-sample normal calibration that degrades under allocation imbalance, sparse events, or a composite null with nuisance parameters. Building on recent work on studentized permutation testing in group-sequential designs \citep{xu2026studentized}, we study a parametric bootstrap calibration for the boundary efficacy null. The method uses the same boundary-null reparametrization and pathwise studentized statistic as the recent permutation approach, but generates the reference distribution from a Bernoulli model fitted under $H_0$. This modest change is useful because the reparametrization generally makes the two transformed arms heteroscedastic: the permutation calibration is well behaved when this variance discrepancy is mild, but can inflate in finite samples at stringent efficacy thresholds. The parametric bootstrap instead resamples each arm from its corresponding heteroscedastic null distribution, improving calibration while preserving stage independence and the pathwise structure; a non-parametric within-arm variant is also developed and compared. We establish the asymptotic validity of the bootstrap test, including pathwise level control and power consistency. Simulation and a re-analysis of the Pfizer--BioNTech COVID-19 vaccine trial show that the parametric bootstrap matches the nominal level where the permutation, Wald, and score tests miscalibrate, while remaining competitive in power.
\end{abstract}



\section{Introduction}
\label{sec:intro}

Group-sequential clinical trials are the standard regulatory framework for evaluating vaccine efficacy \citep{halloran2010design, mehrotra2021clinical}, and have been the workhorse design of the recent SARS-CoV-2 vaccine programs \citep{polack2020safety, baden2021efficacy}. Their key requirement is rigorous Type~I error control across one or more interim analyses against a pre-specified efficacy threshold. The classical implementation uses Wald or score $Z$-tests with asymptotic normal calibration and O'Brien--Fleming (OBF), Pocock, or Lan--DeMets alpha spending. These large-sample approximations degrade under allocation imbalance, sparse events, and the composite efficacy null with a nuisance event-rate parameter. A natural alternative is to replace the normal approximation by a resampling-based reference distribution. To orient the notation used here before Section~\ref{sec:setup}, let $p_v$ and $p_c$ denote the vaccine- and control-arm infection probabilities, let $\VE_0$ be the efficacy threshold, and write $q = 1-\VE_0$; the boundary null is then $p_v = q p_c$. Because this null specifies a non-trivial ratio of arm-specific event probabilities, the two arms have unequal means under the null, so direct permutation of the raw outcomes is invalid. The recent sequential studentized permutation test (SPT) of \citet{xu2026studentized} addresses this by reparametrizing each subject's outcome to equate the transformed arm means under the boundary null. That transformation creates the opportunity for a resampling test, but it also introduces a variance discrepancy between the transformed arms that grows as the efficacy threshold approaches one.

Building on this recent SPT construction, we consider a parametric bootstrap calibration for vaccine-efficacy analyses with planned interim looks. The proposal keeps the boundary-null transformation, studentized statistic, and OBF- (or Pocock-) shaped pathwise summary from the SPT construction, but replaces stage-wise permutation with bootstrap samples drawn from the Bernoulli model under the boundary null (Algorithm~\ref{alg:boot} in Appendix~\ref{app:algorithms}). In this sense the new method is deliberately incremental: it uses the statistic and pathwise structure already motivated by \citet{xu2026studentized}, while changing the calibration step so that the reference paths have the arm-specific variances implied by $p_v = q p_c$. This is promising in the high-threshold settings where permutation calibration can become liberal: at a $0.8$ threshold with $p_c = 0.10$ and $200$ subjects per arm at the first look, the permutation SPT rejects under the null at rate $0.068$ against a nominal $0.025$, rising to $0.183$ at a first-look size of $50$ subjects per arm (Appendix~\ref{app:highve}). The parametric bootstrap test returns near-nominal calibration in these regimes while remaining competitive in power---more powerful than the unstable Wald test in small samples, and, after accounting for achieved size, on par with the score test (Appendix~\ref{app:power}). We also develop a non-parametric variant (SPT-NPBoot) that resamples each reparametrized arm from its own empirical distribution and recentres the arms to a common null mean; it performs comparably to the parametric bootstrap away from the sparse-event boundary but is less stable when events are rare, so we use the parametric bootstrap as the primary method and report the non-parametric comparison in Appendix~\ref{app:npboot}. For the binary endpoints considered here, this model-based step matches the natural Bernoulli data-generating model.

The components of the proposal draw on several mature literatures: classical group-sequential monitoring with O'Brien--Fleming, Pocock, and Lan--DeMets spending functions \citep{obrien1979multiple, pocock1977group, lan1983discrete, jennison2000group}; score-type non-inferiority tests on the binomial relative risk \citep{miettinen1985comparative, farrington1990test}; studentized permutation testing under heteroscedasticity \citep{janssen1997studentized, chung2013exact, pauly2015asymptotic}, whose group-sequential extension for the present setting is given by \citet{xu2026studentized}; related group-sequential resampling ideas for non-Gaussian endpoints, including negative-binomial designs \citep{mutze2019group}; and parametric bootstrap inference \citep{efron1979bootstrap, hall1992bootstrap, davison1997bootstrap}, with \citet{beran1988prepivoting} the original prepivoting analysis. The building blocks are well established; the contribution here is to use a parametric bootstrap to calibrate the recent pathwise studentized statistic under the correct heteroscedastic null distribution, and to quantify when that calibration improves on the permutation predecessor.

The contributions of this paper are fourfold. First, we propose a parametric bootstrap version of the sequential studentized test: a pathwise global first-crossing test that calibrates the boundary-null statistic against Bernoulli bootstrap paths drawn under $H_0$, so that the reference distribution respects the heteroscedasticity induced by the reparametrization. Second, we give a finite-sample diagnosis of why the predecessor permutation calibration can become unreliable at stringent thresholds: the boundary-null variance discrepancy between the two transformed arms grows without bound as the threshold approaches one, creating non-exchangeability that remains visible even at large sample sizes (Appendix~\ref{app:highve}). Third, we provide an asymptotic proof chain for the bootstrap procedure: constrained-MLE consistency, asymptotic normality of the test statistic, single-look and joint multi-look bootstrap consistency, pathwise level control, and power consistency; the argument is comparatively direct because the bootstrap preserves stage independence by construction. Fourth, through a comprehensive simulation study we show that the parametric bootstrap holds the nominal level across allocation imbalance, sparse events, small samples, and stringent efficacy thresholds while remaining competitive in power; a size-adjusted analysis (Appendix~\ref{app:power}) clarifies that its raw-power advantage over conservative Wald and score tests is primarily a consequence of correct calibration, with a genuine efficiency edge over the Wald statistic in small samples, and we benchmark it against a non-parametric bootstrap alternative (Appendix~\ref{app:npboot}).

The remainder of the paper is organized as follows. Section~\ref{sec:setup} introduces the setup and notation, then develops the boundary-null reparametrization, studentized statistic, pathwise summary, and permutation comparator, emphasizing the heteroscedasticity that motivates bootstrap calibration. Section~\ref{sec:method} develops the parametric bootstrap test and its non-parametric variant. Section~\ref{sec:theory} establishes the seven asymptotic results for the bootstrap procedure. Section~\ref{sec:simulation} reports a $27$-scenario simulation study together with a power-curve analysis, comparing the parametric bootstrap with the permutation SPT, Wald, and Rao score tests, and Section~\ref{sec:realdata} illustrates the methods on the Pfizer--BioNTech BNT162b2 COVID-19 vaccine trial. Section~\ref{sec:discussion} gives practical guidance on when to use the method and discusses extensions, limitations, and directions for future work; full step-by-step pseudocode for the two resampling procedures appears in Appendix~\ref{app:algorithms}.

\section{Setup, Notation, and Boundary-Null Transformation}
\label{sec:setup}

Consider a two-arm randomized clinical trial comparing a vaccine arm ($v$) to a control arm ($c$). Let $X_1, \ldots, X_{n_v} \stackrel{\mathrm{iid}}{\sim} \mathrm{Bernoulli}(p_v)$ denote infection indicators in the vaccine arm and $Y_1, \ldots, Y_{n_c} \stackrel{\mathrm{iid}}{\sim} \mathrm{Bernoulli}(p_c)$ in the control arm, where $p_v$ and $p_c$ are the infection probabilities, $n_v$ and $n_c$ are the per-arm totals, and $N = n_v + n_c$ is the total sample size. Throughout, $\lambda \in (0,1)$ denotes the limiting allocation fraction $n_v/N$. Vaccine efficacy is defined as \citep[see, e.g.,][]{halloran2010design}
\[
\VE = 1 - \frac{p_v}{p_c}.
\]

The one-sided superiority hypothesis is
\[
H_0\colon \VE \leq \VE_0 \quad \text{vs.} \quad H_1\colon \VE > \VE_0,
\]
where $\VE_0 \in (0,1)$ is a pre-specified threshold. Define $q = 1 - \VE_0$, so the boundary null $\VE = \VE_0$ is equivalent to $p_v = q \, p_c$.

In a group-sequential design with $K$ interim analyses, data accumulate at pre-specified information fractions $0 < t_1 < \cdots < t_K = 1$. At look~$k$ the cumulative sizes are $n_{v,k}, n_{c,k}$ with allocation ratio $r = n_{v,k}/n_{c,k}$ (and $n_v = n_{v,K}$, $n_c = n_{c,K}$); the stage increments $n_{v,k}^{\mathrm{stage}} = n_{v,k} - n_{v,k-1}$ and $n_{c,k}^{\mathrm{stage}} = n_{c,k} - n_{c,k-1}$ ($n_{v,0} = n_{c,0} = 0$) are the new subjects accruing between looks. Theoretical statements use cumulative quantities, while the implementation resamples at the stage-increment level (Appendix~\ref{app:algorithms}). We write $n_0 = n_{c,1}$ for the control-arm first-look size (the vaccine-arm size is then $r\,n_0$, equal in the balanced design $r=1$); $n_0$, $\{t_k\}$, and $r$ determine all cumulative and stage sizes.

\subsection{Boundary-Null Transformation and the Permutation Comparator}
\label{sec:transform}

At the heart of the framework is the observation that, although the two arms have unequal mean infection probabilities under any positive efficacy threshold, a simple rescaling of the vaccine-arm outcomes restores equality of means under the boundary null. Define the boundary-null transformation
\[
U_i = X_i / q, \qquad V_j = Y_j.
\]
Under $H_0\colon p_v = q \, p_c$ the rescaled vaccine-arm indicators $U_i$ satisfy $\E[U_i] = p_v/q = p_c = \E[V_j]$, matching the control-arm mean exactly. Comparison of the two arms therefore reduces, on the boundary of the null, to a two-sample comparison of equal-mean groups, for which the studentized two-sample machinery, and with it permutation calibration, becomes available.

Writing $\bar{U}_k = n_{v,k}^{-1}\sum_{i=1}^{n_{v,k}} U_i$ and $\bar{V}_k = n_{c,k}^{-1}\sum_{j=1}^{n_{c,k}} V_j$ for the cumulative arm means through look~$k$, and
\[
s_{U,k}^2 = \frac{1}{n_{v,k}-1}\sum_{i=1}^{n_{v,k}} (U_i - \bar{U}_k)^2,
\qquad
s_{V,k}^2 = \frac{1}{n_{c,k}-1}\sum_{j=1}^{n_{c,k}} (V_j - \bar{V}_k)^2,
\]
for the corresponding Bessel-corrected sample variances, the studentized test statistic at look~$k$ is
\begin{equation}\label{eq:T_k}
T_k = \frac{\bar{V}_k - \bar{U}_k}{\sqrt{s_{U,k}^2/n_{v,k} + s_{V,k}^2/n_{c,k}}}.
\end{equation}
Studentization is essential here: although the boundary-null transformation equalizes the arm means, it introduces a heteroscedasticity, developed below, that would invalidate a naive permutation test based on the raw mean difference. The studentized statistic is asymptotically pivotal at the boundary null, making its limiting distribution insensitive to the nuisance event-rate parameter $p_c$. We then aggregate the per-look statistics into the pathwise summary
\[
S = \max_k\{T_k \cdot \sqrt{t_k}\},
\]
the OBF-shaped first-crossing summary of the cumulative $T$-statistic trajectory. The factor $\sqrt{t_k}$ absorbs the information-fraction weighting into the statistic itself, so that a single critical value calibrated against the resampled distribution of $S$ controls the family-wise error across all $K$ looks simultaneously, without recourse to alpha-spending boundaries derived from Brownian-motion limits.

Although the transformation equates the arm means, it does not equate their variances. A direct computation under $H_0$ gives
\begin{equation}\label{eq:variances}
\Var(U_i) = \frac{p_c(1 - q \, p_c)}{q}, \qquad \Var(V_j) = p_c(1 - p_c),
\end{equation}
so the boundary-null variance ratio is
\begin{equation}\label{eq:ratio}
\frac{\Var(U_i)}{\Var(V_j)} = \frac{1 - q \, p_c}{q(1 - p_c)}.
\end{equation}
The factor $q$ in the denominator drives the behavior: as the efficacy threshold approaches one ($q \to 0$), the rescaled vaccine arm becomes increasingly variable while the control-arm variance stays bounded by $p_c(1-p_c)$. Table~\ref{tab:var_ratio} reports the resulting ratios for representative parameter values: below $2.5$ at moderate thresholds, but $5.44$ at $\VE_0 = 0.8$ with $p_c = 0.10$.

\begin{table}[!htbp]
\centering
\caption{Boundary-null variance ratio $\Var(U_i)/\Var(V_j)$ for selected parameter values.}
\label{tab:var_ratio}
\small
\begin{tabular}{lcccccc}
\toprule
& \multicolumn{3}{c}{$p_c = 0.10$} & \multicolumn{3}{c}{$p_c = 0.02$} \\
\cmidrule(lr){2-4} \cmidrule(lr){5-7}
$\VE_0$ & $q$ & $\Var(U)/\Var(V)$ & $1/q$ & $q$ & $\Var(U)/\Var(V)$ & $1/q$ \\
\midrule
0.30 & 0.70 & 1.48 & 1.43 & 0.70 & 1.44 & 1.43 \\
0.50 & 0.50 & 2.11 & 2.00 & 0.50 & 2.02 & 2.00 \\
0.70 & 0.30 & 3.59 & 3.33 & 0.30 & 3.38 & 3.33 \\
0.80 & 0.20 & 5.44 & 5.00 & 0.20 & 5.08 & 5.00 \\
\bottomrule
\end{tabular}
\end{table}

The sequential studentized permutation test (SPT) calibrates $S$ against the stage-wise permutation distribution of the combined transformed sample; full pseudocode is given in Algorithm~\ref{alg:perm}. Its validity rests on the studentized two-sample permutation theory of \citet{chung2013exact}---see also \citet{janssen1997studentized, pauly2015asymptotic} and the group-sequential extension of \citet{xu2026studentized}---under which the studentized statistic converges under the permutation law to the same $N(0,1)$ limit as under the true null even though the combined sample is not exchangeable. This is a first-order asymptotic guarantee, however, and its finite-sample accuracy can deteriorate when the variance ratio is large; in that regime the permutation distribution can drift from the true null distribution and the test can inflate---precisely the behavior documented in Section~\ref{sec:simulation} and Appendix~\ref{app:highve}, which motivates the bootstrap calibration developed next.

\section{Parametric Bootstrap Calibration}
\label{sec:method}

The bootstrap-calibrated variant of the pathwise test replaces the permutation null distribution by a parametric Bernoulli bootstrap drawn directly under $H_0$. The change is localized: the boundary-null reparametrization, the studentized statistic $T_k$, and the pathwise summary $S = \max_k\{T_k \cdot \sqrt{t_k}\}$ are inherited unchanged from Section~\ref{sec:setup}; only the mechanism for generating the null reference distribution differs. By drawing each arm from its correct heteroscedastic null distribution rather than from a common permuted pool, the bootstrap by construction respects the variance ratio~\eqref{eq:ratio} and avoids the finite-sample inflation that the permutation calibration suffers at stringent efficacy thresholds.

To draw under $H_0$ we need the nuisance event-rate $p_c$, since the boundary null $p_v = q\,p_c$ fixes only the ratio of the two arm probabilities. We estimate it by constrained maximum likelihood under the boundary null. The exact constrained MLE $\hat{p}_c^{\mathrm{ex}}$ solves a quadratic score equation; in the non-inferiority literature on binomial proportions it is standard to replace it by the linearized Farrington--Manning pooled estimator \citep{farrington1990test, miettinen1985comparative},
\begin{equation}\label{eq:mle}
\tilde{p}_c = \frac{\sum_{i=1}^{n_v} X_i + \sum_{j=1}^{n_c} Y_j}{q \, n_v + n_c},
\end{equation}
the unique $p_c$ for which the combined sample's empirical mean matches its boundary-null expectation. Both estimators are $\sqrt{N}$-consistent under $p_v = q\,p_c$; in our simulation grids their absolute difference was uniformly small (maximum below $5\times 10^{-3}$), with no detectable effect on rejection rates. We adopt $\tilde{p}_c$ (projected to $[0,\min(1,1/q)]$ when needed to keep the bootstrap draws in the parameter space) as the default and write $\hat{p}_c$ when the distinction is immaterial. The asymptotic results of Section~\ref{sec:theory} require only $\sqrt{N}$-consistency of the nuisance estimator and so apply to either choice; Theorem~\ref{thm:mle} records the two asymptotic variances.

With $\hat{p}_c$ in hand, each bootstrap path generates each arm stage-by-stage from $\mathrm{Bernoulli}(q\hat{p}_c)$ (vaccine) and $\mathrm{Bernoulli}(\hat{p}_c)$ (control) under the boundary null, computes the pathwise summary $S_b^*$ from the resulting synthetic trajectory, and the observed $S_{\mathrm{obs}}$ is then referred to the empirical distribution of $\{S_b^*\}_{b=1}^B$; full pseudocode is given in Algorithm~\ref{alg:boot}. The crucial difference from the permutation SPT lies in the resampling step: instead of permuting the combined transformed sample, the bootstrap draws fresh Bernoulli observations from the estimated null distributions, so the synthetic vaccine-arm data has variance $q\hat{p}_c(1 - q\hat{p}_c)$ and the control-arm data has variance $\hat{p}_c(1 - \hat{p}_c)$, correctly reflecting the heteroscedasticity~\eqref{eq:variances}. The cost of this gain is a Bernoulli-model assumption: where the permutation SPT inherits asymptotic validity from the conditions of \citet{chung2013exact} regardless of the underlying distribution, the bootstrap presupposes that the outcomes are Bernoulli. In vaccine-efficacy trials with binary endpoints that assumption is exact, so the tradeoff is benign in the present setting.

Two implementation notes. First, the bootstrap is far cheaper than the permutation: each path needs only $2K$ binomial draws versus $O(n)$ operations per permuted stage, a $50$--$250\times$ per-replicate speedup at typical trial sizes. Second, the bootstrap procedure estimates $\hat{p}_c$ from the full cumulative data and then generates bootstrap data stage by stage; re-estimating $\hat{p}_c$ at each look would change it only by $O_p(N^{-1/2})$, and the full-data estimate yields a more stable null distribution, so we use it throughout. Because the pathwise calibration evaluates the whole trajectory at the end of the trial, this is consistent with the testing protocol.

A non-parametric counterpart of this bootstrap is also available. Rather than drawing from a Bernoulli law whose single parameter fixes both the null mean and the variance of each arm, the non-parametric bootstrap (SPT-NPBoot) resamples within each arm from its own empirical distribution of transformed observations and recentres the two arms to the common null mean $\hat{p}_c$, so that the boundary null is imposed on the means while each arm retains its \emph{observed} variance. This respects the heteroscedasticity~\eqref{eq:variances} empirically rather than through the Bernoulli model, and is therefore closer in spirit to the distribution-free permutation SPT while still resampling under $H_0$. For binary endpoints the two bootstraps are closely related, since a single proportion determines an arm's empirical variance; in our simulations the SPT-NPBoot is well calibrated and competitive in power away from the sparse-event boundary, but is more fragile when an arm has few or no events, because the resampled arm then carries little or no variability. We use the parametric bootstrap as the primary method throughout and report the full head-to-head comparison in Appendix~\ref{app:npboot}.

\section{Asymptotic Theory}
\label{sec:theory}

We establish the asymptotic validity of the parametric bootstrap procedure in seven results: Theorem~\ref{thm:mle} (constrained MLE), Theorem~\ref{thm:normality} (CLT for $T_k$ at the boundary null), Theorem~\ref{thm:single_perm} (permutation analogue for the comparator, from cited prior work), Theorems~\ref{thm:single_boot}--\ref{thm:joint_boot} (single-look and joint multi-look bootstrap consistency), Theorem~\ref{thm:level} (level control), and Theorem~\ref{thm:power} (power consistency). Let $N = n_v + n_c$. Condition~\ref{cond:regularity} is the usual fixed-look, increasing-information asymptotic regime for group-sequential designs \citep{jennison2000group, proschan2006statistical}.

\begin{condition}\label{cond:regularity}
\begin{enumerate}
\item[(i)] $n_v / N \to \lambda \in (0, 1)$ as $N \to \infty$.
\item[(ii)] $q \in (0, 1)$ is fixed and $p_c \in (0, 1)$.
\item[(iii)] The number of looks $K$ and the information fractions $0 < t_1 < \cdots < t_K = 1$ are fixed.
\item[(iv)] Sample sizes accumulate proportionally to information: $n_{v,k}/n_v \to t_k$ and $n_{c,k}/n_c \to t_k$ for each $k = 1, \ldots, K$.
\end{enumerate}
\end{condition}

\begin{theorem}[Consistency of the exact constrained MLE]\label{thm:mle}
Under the boundary null $p_v = q \, p_c$ and Condition~\ref{cond:regularity}, the exact constrained MLE $\hat{p}_c^{\mathrm{ex}}$ satisfies
\[
\hat{p}_c^{\mathrm{ex}} \pconv p_c, \qquad
\sqrt{N}(\hat{p}_c^{\mathrm{ex}} - p_c) \dconv N(0, \sigma_{\mathrm{ex}}^2),
\]
as $N \to \infty$, where $\sigma_{\mathrm{ex}}^2$ is the inverse expected per-observation Fisher information,
\[
\sigma_{\mathrm{ex}}^2 = \left[\frac{\lambda \, q}{p_c(1 - q \, p_c)} + \frac{1 - \lambda}{p_c(1 - p_c)}\right]^{-1}.
\]
The linearized estimator $\tilde{p}_c$ in~\eqref{eq:mle} is also $\sqrt{N}$-consistent, with asymptotic variance
$\sigma_{\mathrm{lin}}^2 = [\lambda q\,p_c(1-q\,p_c) + (1-\lambda) p_c(1-p_c)]/(q\lambda + 1 - \lambda)^2$,
which satisfies $\sigma_{\mathrm{lin}}^2 \geq \sigma_{\mathrm{ex}}^2$ by the Cram\'er--Rao bound. Theorems~\ref{thm:normality}--\ref{thm:power} below require only $\sqrt{N}$-consistency of the nuisance estimator and so apply to $\hat{p}_c^{\mathrm{ex}}$, $\tilde{p}_c$, or any other $\sqrt{N}$-consistent estimator, which we denote by $\hat{p}_c$ throughout.
\end{theorem}

\begin{theorem}[Asymptotic normality of the test statistic]\label{thm:normality}
Under the boundary null $p_v = q \, p_c$ and Condition~\ref{cond:regularity}, for each look $k$,
\[
T_k \dconv N(0, 1) \quad \text{as } N \to \infty.
\]
\end{theorem}

\begin{theorem}[Permutation consistency]\label{thm:single_perm}
Let $T_k^{\mathrm{perm}}$ be the studentized statistic at look~$k$ recomputed after a uniform random permutation of the combined transformed sample as in the stage-wise SPT procedure, and let $\mathbf{T}^{\mathrm{perm}} = (T_1^{\mathrm{perm}}, \ldots, T_K^{\mathrm{perm}})$. Under the boundary null and Condition~\ref{cond:regularity}:
\begin{enumerate}
\item[(i)] (Single look.) For each $k$, $\sup_x \bigl|\Prob^{\mathrm{perm}}(T_k^{\mathrm{perm}} \leq x \mid \mathrm{data}) - \Prob_0(T_k \leq x)\bigr| \pconv 0$.
\item[(ii)] (Joint multi-look.) $d_{\mathrm{BL}}\bigl(\mathcal{L}^{\mathrm{perm}}(\mathbf{T}^{\mathrm{perm}}),\,\mathcal{L}(\mathbf{T})\bigr) \pconv 0$, with $d_{\mathrm{BL}}$ the bounded Lipschitz metric on $\Rn^K$ and $\mathcal{L}(\mathbf{T})$ multivariate normal, $\Cov(T_j, T_k) = \sqrt{t_{j \wedge k}/t_{j \vee k}}$.
\end{enumerate}
\end{theorem}

\noindent Part (i) is the studentized two-sample permutation theorem of \citet{chung2013exact}; part (ii) is the group-sequential extension of \citet{xu2026studentized}. See also \citet{janssen1997studentized,pauly2015asymptotic} for the underlying machinery. The proofs are in the cited prior work and are not reproduced here.

\begin{theorem}[Bootstrap consistency, single look]\label{thm:single_boot}
Let $T_k^*$ denote the bootstrap studentized statistic at look~$k$ generated from $\mathrm{Bernoulli}(q \hat{p}_c)$ and $\mathrm{Bernoulli}(\hat{p}_c)$ draws using any $\sqrt{N}$-consistent estimator $\hat{p}_c$. Under the boundary null and Condition~\ref{cond:regularity},
\[
\sup_x \left|\Prob^*(T_k^* \leq x) - \Prob_0(T_k \leq x)\right| \pconv 0,
\]
where $\Prob^*$ denotes the bootstrap probability conditional on the observed data and $\Prob_0$ denotes the boundary-null distribution.
\end{theorem}

\begin{theorem}[Joint bootstrap consistency, multi-look]\label{thm:joint_boot}
Let $\mathbf{T} = (T_1, \ldots, T_K)$ and let $\mathbf{T}^* = (T_1^*, \ldots, T_K^*)$. Under the boundary null and Condition~\ref{cond:regularity},
\[
d_{\mathrm{BL}}\bigl(\mathcal{L}^*(\mathbf{T}^*),\; \mathcal{L}(\mathbf{T})\bigr) \pconv 0,
\]
where $d_{\mathrm{BL}}$ is the bounded Lipschitz metric on $\Rn^K$. The limit $\mathcal{L}(\mathbf{T})$ is the multivariate normal distribution with mean zero and Brownian-motion correlation $\Cov(T_j, T_k) = \sqrt{t_j / t_k}$ for $j \leq k$.
\end{theorem}

\begin{theorem}[Asymptotic level control, fixed $p_c$]\label{thm:level}
Define $S = \max_k\{T_k \cdot \sqrt{t_k}\}$, its observed value $S_{\mathrm{obs}}$, and the ideal bootstrap $p$-value $\hat{p}_\infty = \Prob^*(S^* \geq S_{\mathrm{obs}} \mid \text{data})$. Fix any $p_c \in (0,1)$. Under Condition~\ref{cond:regularity}, for any $\alpha \in (0,1)$ the following hold as $\min_k(n_{v,k}, n_{c,k}) \to \infty$:
\begin{enumerate}
\item[(i)] (Boundary level.) At the boundary null $\VE = \VE_0$ ($p_v = q\,p_c$),
$\Prob_{\VE_0,\,p_c}(\hat{p}_\infty \leq \alpha) \to \alpha$.
\item[(ii)] (Strict-interior conservatism.) At any fixed $\VE < \VE_0$,
$\Prob_{\VE,\,p_c}(\hat{p}_\infty \leq \alpha) \to 0$.
\end{enumerate}
\end{theorem}

\begin{remark}[Interior conservatism and the supremum]
At interior $p_v = (q + \epsilon)\,p_c$, $T_k \pconv -\infty$, giving (ii). For local sequences $p_v^{(N)} = q\,p_c + h_N/\sqrt{N}$, Appendix~\ref{app:proofs} shows $\mathbf{T}^{(N)} \dconv \mathbf{Z} - \mathbf{c}\,h$ with $\mathbf{c} > 0$, and monotonicity of $g(\mathbf{z}) = \max_k z_k \sqrt{t_k}$ in each coordinate bounds the rejection probability by $\alpha$, so $\sup_{\VE \leq \VE_0} \Prob_{\VE, p_c}(\hat{p}_\infty \leq \alpha) \to \alpha$ at fixed $p_c$, attained at the boundary.
\end{remark}

\begin{remark}[Finite Monte Carlo]\label{rem:finiteB}
The implemented SPT-Boot reports the Monte Carlo $p$-value $\hat{p}_B = (1 + \#\{b : S_b^* \geq S_{\mathrm{obs}}\})/(B+1)$, which equals the ideal $\hat{p}_\infty$ to within $O_p(B^{-1/2})$ uniformly in $S_{\mathrm{obs}}$ by the Dvoretzky--Kiefer--Wolfowitz inequality. Theorem~\ref{thm:level} therefore holds with $\hat{p}_B$ in place of $\hat{p}_\infty$ for any sequence $B = B_N \to \infty$.
\end{remark}

\begin{theorem}[Power consistency]\label{thm:power}
Under the fixed alternative $H_1\colon \VE = \VE_1 > \VE_0$ (equivalently $p_v = (1 - \VE_1)p_c < q\, p_c$),
\[
\Prob(\hat{p}_\infty \leq \alpha \mid H_1) \to 1 \quad \text{as } \min_k(n_{v,k}, n_{c,k}) \to \infty,
\]
for any $\alpha \in (0,1)$.
\end{theorem}

\begin{remark}[Expected second-order refinement]
Because the bootstrap calibrates a studentized (asymptotically pivotal) statistic, the prepivoting theory of \citet{beran1988prepivoting} and the Edgeworth analysis of \citet{hall1992bootstrap} suggest a level approximation of order $\Op(n^{-1})$ rather than the normal approximation's $O(n^{-1/2})$; a formal proof requires lattice-Cram\'er conditions and control of the nuisance-estimation error, which we do not pursue.
\end{remark}

Proofs are in Appendix~\ref{app:proofs}. The bootstrap generates stage-$k$ data independently, matching the trial's accrual, so the joint result (Theorem~\ref{thm:joint_boot}) follows from the single-look one (Theorem~\ref{thm:single_boot}) by continuous mapping from independent stage increments to cumulative statistics---a simpler argument than the permutation theory, which must show that the permutation law of a non-exchangeable sample converges to the correct limit.

\section{Simulation Study}
\label{sec:simulation}

\subsection{Design}

We conducted a Monte Carlo simulation study to evaluate the parametric bootstrap test (SPT-Boot) against its permutation predecessor (SPT-Perm), the Wald $Z$-test, and the Rao score test across $27$ core scenarios organized into eight groups (A--H). Group~A varies the vaccine-to-control allocation ratio from $1{:}1$ to $4{:}1$, at $p_c = 0.10$, $\VE_0 = 0.5$, $n_0 = 200$, with a two-look design at information fractions $(1/2, 1)$. Group~B varies the control infection rate $p_c \in \{0.02, 0.05, 0.20\}$ under the null. Group~C varies the efficacy threshold $\VE_0 \in \{0.3, 0.7, 0.8\}$ under the null. Group~D considers small-sample, early-look settings with stage sizes $n_0 \in \{25, 50\}$ and information fractions $(1/4, 1)$ or $(1/3, 1)$. Group~E examines local alternatives $\VE_{\mathrm{true}} = \VE_0 + \delta$ with $\delta \in \{0.05, 0.10, 0.15\}$ across allocation ratios and event rates. Group~F uses a three-look design ($K = 3$) with information fractions $(1/3, 2/3, 1)$. Group~G stress-tests combinations of imbalance, rare events, and high efficacy thresholds. Group~H comprises two high-power scenarios: $n_0 = 500$ with $\delta = 0.20$, and $n_0 = 200$ with $\delta = 0.30$. To document the power attainable in realistic, well-powered trials, two further blocks are reported in Table~\ref{tab:power}: block~I extends the baseline series to larger effects ($\delta$ up to $0.40$), and group~J collects six adequately powered designs that vary the sample size ($n_0 = 300$--$500$), the event rate ($p_c = 0.20$), the allocation ($2{:}1$), and the number of looks. We also trace the full baseline power curve over $\delta \in \{0.05, 0.10, \ldots, 0.40\}$ (Figure~\ref{fig:panel}c and Appendix~\ref{app:power}) and, throughout, evaluate the non-parametric bootstrap variant (SPT-NPBoot) of Section~\ref{sec:method}; to keep the main tables focused on the primary method, the head-to-head SPT-Boot/SPT-NPBoot comparison is deferred to Appendix~\ref{app:npboot}.

All tests used one-sided $\alpha = 0.025$. The SPT-Perm and SPT-Boot used pathwise first-crossing calibration with $B = 5{,}000$ paths and the OBF-shape summary statistic $S = \max_k\{T_k \cdot \sqrt{t_k}\}$, where the shape factor $\sqrt{t_k}$ is absorbed into the statistic and the critical value is obtained directly from the resampled distribution of~$S$. The Wald and score tests, by contrast, monitor unscaled $Z$-statistics against O'Brien--Fleming-type alpha-spending boundaries calibrated via Brownian-motion simulation under the Lan--DeMets spending function. All four methods therefore share the same OBF \emph{shape}, but differ in whether that shape enters through the statistic (SPT-Perm, SPT-Boot) or through the boundary (Wald, score). Each scenario was replicated $5{,}000$ times. The baseline scenario uses $n_0 = 200$ subjects per arm at the first look (400 per arm total for the two-look design), yielding approximately 40 expected control-arm events at the final analysis with $p_c = 0.10$.

The Wald $Z$-test uses the delta-method variance of the log risk ratio $\hat{\theta}_k = \log(\hat{p}_{v,k}/\hat{p}_{c,k})$ tested against $\theta_0 = \log q$, and the Rao score test uses the efficient score for $\theta = \log(p_v/p_c)$ evaluated at the exact constrained MLE under $H_0$. Both are monitored against O'Brien--Fleming boundaries calibrated by Brownian-motion simulation under the Lan--DeMets spending function, whereas the SPT-Perm and SPT-Boot refer the observed $S$ to its resampled distribution; full formulas for the two $Z$-statistics are given in Appendix~\ref{app:waldscore}.

\subsection{Results: Type I error}

Table~\ref{tab:type1} presents the empirical Type~I error rates for all 16 null scenarios. The nominal level is $\alpha = 0.025$.

\begin{table}[!htbp]
\centering
\caption{Empirical Type~I error rates under the boundary null ($\alpha = 0.025$, one-sided). ``Ratio'' denotes the vaccine-to-control allocation ratio. Bold indicates the value closest to the nominal $\alpha = 0.025$. Monte Carlo standard error: $\mathrm{SE} \approx 0.0022$ (for $\hat{p} = 0.025$, $N_{\mathrm{sim}} = 5{,}000$). $^\dagger$G2 is a degenerate boundary case: expected vaccine-arm events $\approx 0.8$ at the final analysis, too few for meaningful inference by any method.}
\label{tab:type1}
\footnotesize
\begin{tabular}{llcccccccc}
\toprule
Group & Scenario & Ratio & $p_c$ & $\VE_0$ & $n_0$ & SPT-Boot & SPT-Perm & Wald & Score \\
\midrule
A1 & Balanced    & 1:1 & 0.10 & 0.50 & 200 & \textbf{0.024} & 0.031 & 0.019 & 0.022 \\
A2 & Imbalanced  & 2:1 & 0.10 & 0.50 & 200 & 0.029 & 0.037 & 0.028 & 0.029 \\
A3 & Imbalanced  & 3:1 & 0.10 & 0.50 & 200 & \textbf{0.023} & 0.032 & \textbf{0.024} & \textbf{0.024} \\
A4 & Imbalanced  & 4:1 & 0.10 & 0.50 & 200 & \textbf{0.027} & 0.040 & 0.030 & 0.031 \\
\midrule
B1 & Rare events & 1:1 & 0.02 & 0.50 & 200 & 0.021 & 0.035 & 0.001 & 0.014 \\
B2 & Low events  & 1:1 & 0.05 & 0.50 & 200 & 0.020 & 0.033 & 0.015 & 0.017 \\
B3 & Moderate    & 1:1 & 0.20 & 0.50 & 200 & \textbf{0.025} & 0.030 & 0.021 & 0.023 \\
\midrule
C1 & $\VE_0 = 0.3$ & 1:1 & 0.10 & 0.30 & 200 & 0.028 & 0.030 & 0.023 & \textbf{0.026} \\
C2 & $\VE_0 = 0.7$ & 1:1 & 0.10 & 0.70 & 200 & 0.020 & 0.049 & 0.013 & 0.016 \\
C3 & $\VE_0 = 0.8$ & 1:1 & 0.10 & 0.80 & 200 & \textbf{0.024} & 0.068 & 0.008 & 0.015 \\
\midrule
D1 & Small, early & 1:1 & 0.10 & 0.50 & 25 & \textbf{0.024} & 0.039 & 0.003 & 0.017 \\
D2 & Small, early & 1:1 & 0.10 & 0.50 & 50 & \textbf{0.024} & 0.033 & 0.017 & 0.023 \\
D3 & Small, $t_1\!=\!1/3$ & 1:1 & 0.10 & 0.50 & 25 & 0.021 & 0.045 & 0.001 & 0.016 \\
\midrule
F1 & Three-look & 1:1 & 0.10 & 0.50 & 100 & \textbf{0.025} & 0.035 & 0.016 & 0.020 \\
\midrule
G1 & Stress: imbal. & 3:1 & 0.05 & 0.50 & 50 & 0.020 & 0.042 & 0.016 & 0.021 \\
G2$^\dagger$ & Stress: high VE & 1:1 & 0.02 & 0.80 & 100 & 0.000 & 0.097 & 0.000 & 0.000 \\
\bottomrule
\end{tabular}
\end{table}

The SPT-Boot achieves near-nominal Type~I error in every non-degenerate scenario, with rejection rates between $0.020$ and $0.029$ across all $15$ such cells---always within three Monte Carlo standard errors of $0.025$. The improvement is most dramatic at high efficacy thresholds, where the variance ratio is largest: the SPT-Perm inflates to $0.049$ at $\VE_0 = 0.7$ (C2) and to $0.068$ at $\VE_0 = 0.8$ (C3, nearly three times nominal), while the SPT-Boot holds $0.020$ and $0.024$. This confirms that the bootstrap's correct handling of heteroscedasticity removes the inflation caused by the permutation's exchangeability assumption.

The same pattern holds across the other stress axes. Under rare events (B1: $p_c = 0.02$) the SPT-Boot is mildly conservative ($0.021$), far better calibrated than the Wald test ($0.001$); under allocation imbalance (A2--A4) it tracks the nominal level ($0.023$--$0.029$) while the SPT-Perm is consistently liberal ($0.032$--$0.040$); and in the small-sample cells (D1--D3) it stays at $0.021$--$0.024$ while both the Wald test and the SPT-Perm deviate. The Wald test is conservative throughout, especially under rare events and small samples, and the score test is intermediate.

The single exception is the degenerate scenario G2 ($p_c = 0.02$, $\VE_0 = 0.8$, $n_0 = 100$), where the expected number of vaccine-arm events at the final analysis is below one: the SPT-Boot, Wald, and score tests all reject at $0.000$, while the SPT-Perm inflates to $0.097$ through its reliance on the discrete permutation distribution. This is a sample-size limitation rather than a deficiency of any particular calibration. A dot-chart summarising Table~\ref{tab:type1} appears in Appendix~\ref{app:figures}.

\subsection{Results: Power}

Table~\ref{tab:power} presents empirical rejection rates under the alternative hypothesis for all 20 alternative scenarios; block~I1--I3 extends the baseline series E1--E3 to larger effects, and block~J1--J6 reports a range of adequately powered designs that vary the sample size, event rate, allocation, and number of looks.

\begin{table}[!htbp]
\centering
\caption{Empirical power under alternative hypotheses. $\delta = \VE_{\mathrm{true}} - \VE_0$ denotes the departure from the boundary null. Bold indicates the highest power among methods with acceptable Type~I error control. Monte Carlo SE $\sqrt{\hat{p}(1-\hat{p})/5000} \leq 0.0071$ (maximised at $\hat{p} = 0.5$; e.g.\ $0.0057$ at $\hat{p} = 0.80$).}
\label{tab:power}
\footnotesize
\begin{tabular}{llcccccccc}
\toprule
Group & Scenario & Ratio & $p_c$ & $\VE_0$ & $\delta$ & SPT-Boot & SPT-Perm & Wald & Score \\
\midrule
E1 & $\delta = 0.05$  & 1:1 & 0.10 & 0.50 & 0.05 & \textbf{0.052} & 0.067 & 0.042 & 0.049 \\
E2 & $\delta = 0.10$  & 1:1 & 0.10 & 0.50 & 0.10 & \textbf{0.122} & 0.154 & 0.102 & 0.115 \\
E3 & $\delta = 0.15$  & 1:1 & 0.10 & 0.50 & 0.15 & \textbf{0.214} & 0.252 & 0.186 & 0.202 \\
\midrule
E4 & Imbalanced 2:1   & 2:1 & 0.10 & 0.50 & 0.10 & \textbf{0.160} & 0.197 & 0.156 & 0.159 \\
E5 & Imbalanced 3:1   & 3:1 & 0.10 & 0.50 & 0.10 & 0.184 & 0.229 & 0.189 & \textbf{0.193} \\
E6 & Rare events      & 1:1 & 0.05 & 0.50 & 0.10 & \textbf{0.071} & 0.100 & 0.050 & 0.060 \\
E7 & $\VE_0 = 0.7$    & 1:1 & 0.10 & 0.70 & 0.10 & \textbf{0.183} & 0.301 & 0.140 & 0.164 \\
\midrule
F2 & Three-look       & 1:1 & 0.10 & 0.50 & 0.10 & \textbf{0.087} & 0.115 & 0.064 & 0.075 \\
G3 & Stress: power    & 3:1 & 0.05 & 0.50 & 0.10 & 0.055 & 0.094 & 0.048 & \textbf{0.060} \\
\midrule
H1 & $n_0\!=\!500$, $\delta\!=\!0.20$ & 1:1 & 0.10 & 0.50 & 0.20 & \textbf{0.753} & 0.777 & 0.739 & 0.747 \\
H2 & $\delta = 0.30$  & 1:1 & 0.10 & 0.50 & 0.30 & \textbf{0.757} & 0.793 & 0.724 & 0.747 \\
\midrule
\multicolumn{10}{l}{\textit{Increasing effect at the baseline design (continues E1--E3)}} \\
I1 & $\delta = 0.20$  & 1:1 & 0.10 & 0.50 & 0.20 & \textbf{0.370} & 0.406 & 0.324 & 0.347 \\
I2 & $\delta = 0.25$  & 1:1 & 0.10 & 0.50 & 0.25 & \textbf{0.544} & 0.602 & 0.509 & 0.536 \\
I3 & $\delta = 0.40$  & 1:1 & 0.10 & 0.50 & 0.40 & \textbf{0.978} & 0.986 & 0.973 & 0.977 \\
\midrule
\multicolumn{10}{l}{\textit{Adequately powered designs (varying size, event rate, allocation, looks)}} \\
J1 & $n_0\!=\!400$              & 1:1 & 0.10 & 0.50 & 0.25 & \textbf{0.868} & 0.884 & 0.856 & 0.862 \\
J2 & $n_0\!=\!500$              & 1:1 & 0.10 & 0.50 & 0.25 & \textbf{0.931} & 0.937 & 0.922 & 0.925 \\
J3 & High events, $n_0\!=\!300$ & 1:1 & 0.20 & 0.50 & 0.20 & \textbf{0.842} & 0.856 & 0.834 & 0.840 \\
J4 & Imbalanced, $n_0\!=\!400$  & 2:1 & 0.10 & 0.50 & 0.25 & \textbf{0.966} & 0.973 & 0.966 & 0.966 \\
J5 & Three-look, $n_0\!=\!300$  & 1:1 & 0.10 & 0.50 & 0.25 & \textbf{0.895} & 0.910 & 0.885 & 0.890 \\
J6 & $n_0\!=\!300$              & 1:1 & 0.10 & 0.50 & 0.30 & \textbf{0.908} & 0.927 & 0.901 & 0.908 \\
\bottomrule
\end{tabular}
\end{table}

The SPT-Boot preserves the power advantage of the permutation approach over both the Wald and score tests across most scenarios. In the high-power scenarios (H1 and H2), the SPT-Boot achieves power $0.753$ and $0.757$, compared to $0.739$/$0.724$ for the Wald test and $0.747$/$0.747$ for the score test. In moderate-power scenarios (E1--E3), the SPT-Boot outperforms the Wald test by $1$--$3$ percentage points and the score test by $0.3$--$1.2$ percentage points.

The SPT-Perm attains the highest raw rejection rates everywhere, but this largely reflects its inflated Type~I error: it rejects more often under both the null \emph{and} the alternative, so its apparent power advantage is not a fair one. Among the validly-calibrated tests, the SPT-Boot is at least as powerful as the Wald test in every alternative scenario and at least as powerful as the score test in all but the two high-imbalance settings (E5 and G3), where the score test is marginally higher. The largest SPT-Perm/SPT-Boot gap, at E7 ($\VE_0 = 0.7$: $0.301$ versus $0.183$), coincides with the SPT-Perm's worst Type~I inflation (Table~\ref{tab:type1}, C2: $0.049$), confirming that the gap is a size artefact.

Because the four tests do not share a common achieved size, raw power comparisons are partly confounded. A formal size-adjusted comparison---recalibrating every method to exactly $\alpha = 0.025$ against its own null distribution---is reported in Appendix~\ref{app:power}. It shows that in moderate-to-large samples the studentized SPT statistic and the Wald and score statistics have essentially \emph{identical} size-adjusted power, so the SPT-Boot's raw-power advantage over the asymptotic tests is primarily one of correct calibration (it spends the full $\alpha$ where the conservative Wald and score tests do not), rather than a more powerful statistic; in small samples (e.g.\ $n_0 = 50$, $\delta = 0.30$: size-adjusted power $0.24$ versus $0.15$ for Wald) the SPT statistic also retains a genuine efficiency edge over the unstable Wald log-risk-ratio statistic. Since a real trial must use the nominal cutoff, the calibration advantage is nonetheless a real, usable gain.

\begin{figure}[!htbp]
\centering
\includegraphics[width=\textwidth]{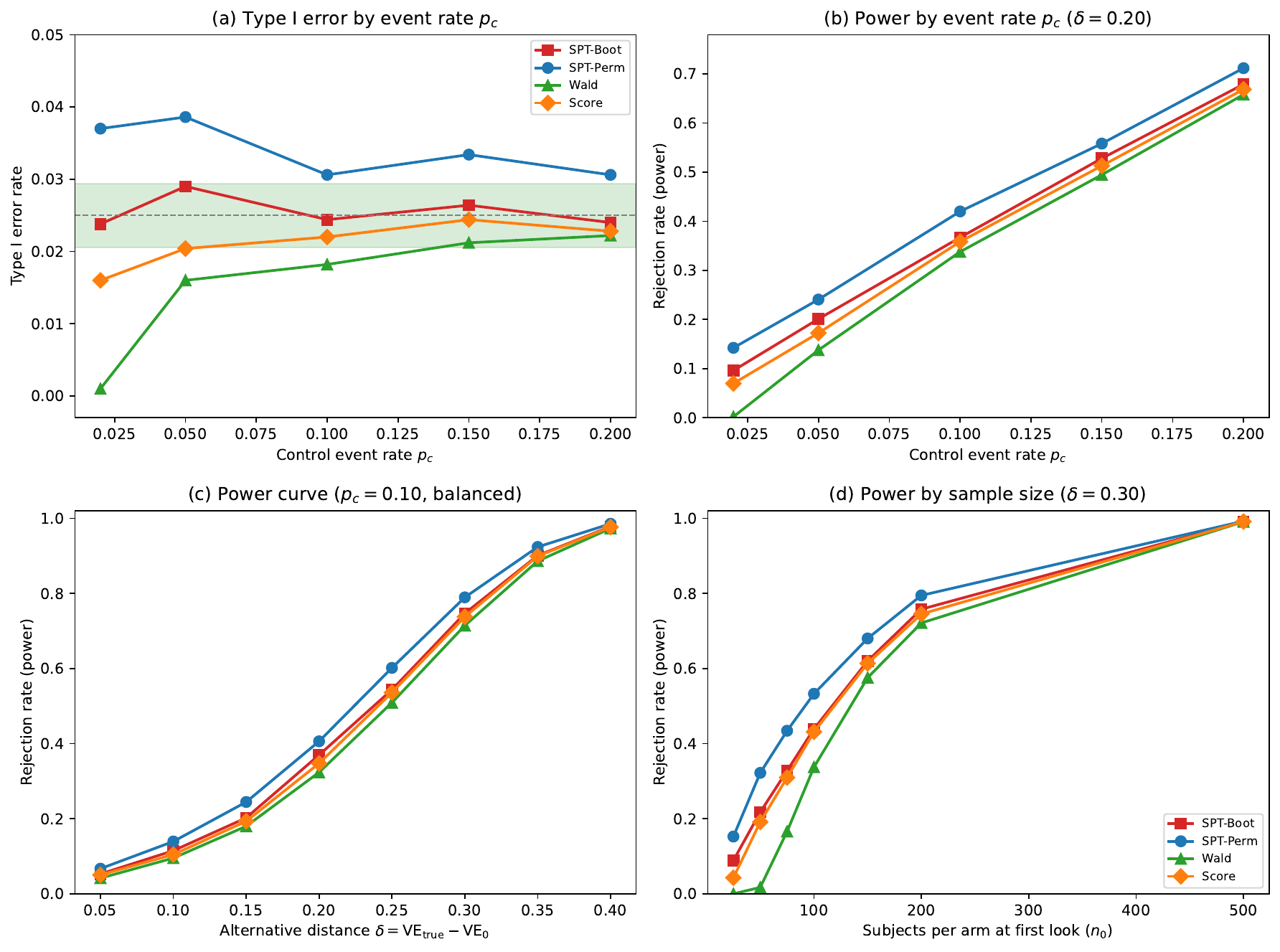}
\caption{The SPT-Boot controls the Type~I error while remaining competitive in power. SPT-Boot, SPT-Perm, Wald $Z$-test, and Rao score test ($5{,}000$ replications, $5{,}000$ resampling paths; $\VE_0 = 0.5$, balanced allocation, two-look OBF). Power gaps in (b)--(d) are raw, nominal-cutoff comparisons; see Appendix~\ref{app:power} for the size-adjusted analysis. (a)~Type~I error by control event rate $p_c$ (the dashed line is the nominal $\alpha = 0.025$ and the green band is $\alpha \pm 2\,\mathrm{SE}$). (b)~Power by control event rate $p_c$ at $\delta = 0.20$. (c)~Power curve against the alternative distance $\delta = \VE_{\mathrm{true}} - \VE_0$ ($p_c = 0.10$, $n_0 = 200$). (d)~Power by per-arm first-look size $n_0$ at $\delta = 0.30$ ($p_c = 0.10$). Monte Carlo SE $\sqrt{\hat{p}(1-\hat{p})/5000} \leq 0.0071$ (maximised at $\hat{p} = 0.5$); in the Type~I panel~(a) it is $\approx 0.0022$ at $\hat{p} = 0.025$.}
\label{fig:panel}
\end{figure}

Many of the alternative scenarios in Table~\ref{tab:power} deliberately stress the methods at small local departures ($\delta \leq 0.15$) and under imbalance or rare events, where power is necessarily modest at $n_0 = 200$; these probe calibration near the boundary and are not meant to suggest that the test is underpowered in general. At the same baseline design, the companion power-curve run plotted in Figure~\ref{fig:panel}(c) makes the point directly: the SPT-Boot's power climbs from $0.05$ at $\delta = 0.05$ through $0.21$ at $\delta = 0.15$, $0.37$ at $\delta = 0.20$, and $0.75$ at $\delta = 0.30$ to $0.98$ at $\delta = 0.40$, exceeding $80\%$ by $\delta \approx 0.33$. The complete grid is tabulated in Appendix~\ref{app:power}, with selected larger-effect rows also reported as block~I in Table~\ref{tab:power}; throughout the curve, the SPT-Boot's rejection rate exceeds those of the Wald and score tests and stays within a few percentage points of the size-inflated permutation SPT. Group~J complements this by holding the effect at conventional design values and varying the trial geometry instead: across larger samples ($n_0 = 300$--$500$), a higher event rate ($p_c = 0.20$), $2{:}1$ allocation, and a three-look design, the SPT-Boot attains $0.84$--$0.97$ power, at or above the Wald and score tests in every case. The companion sample-size sweep in Table~\ref{tab:vsn} makes the same point in the other direction: at $\delta = 0.30$ the SPT-Boot reaches power $0.99$ by $n_0 = 500$.

Figure~\ref{fig:panel} summarises both messages in four panels. Panel~(a) plots Type~I error against the control event rate $p_c$: the SPT-Boot holds the nominal level across the whole range ($0.024$--$0.029$), whereas the SPT-Perm is uniformly liberal ($0.030$--$0.039$) and the Wald test is severely conservative at rare events (rejecting at $0.001$ when $p_c = 0.02$). Panel~(b) plots power against $p_c$ at a fixed alternative ($\delta = 0.20$): the SPT-Boot's rejection rate exceeds those of the Wald and score tests at every event rate, with the largest margin at $p_c = 0.02$ (power $0.096$ versus $0.002$ for Wald and $0.070$ for the score test). Panel~(c) shows the full power curve at the baseline scenario, with power rising smoothly from $0.05$ at $\delta = 0.05$ to $0.98$ at $\delta = 0.40$ and the SPT-Boot lying above the Wald and score curves throughout while tracking the (size-inflated) SPT-Perm closely; panel~(d) plots power against the per-arm first-look size $n_0$ at $\delta = 0.30$, with the same ordering. The unambiguous gain is in panel~(a): the SPT-Boot is the only method that holds the nominal level everywhere. The power gaps in panels~(b)--(d) are raw, nominal-cutoff comparisons; because the Wald and score tests are conservative, much of the SPT-Boot's apparent power edge reflects its correct calibration rather than a more powerful statistic, as the size-adjusted analysis of Appendix~\ref{app:power} makes explicit. The numerical values underlying panels~(a)--(c) are tabulated there.

\subsection{Effect of sample size}
\label{sec:samplesize}

To examine how performance varies with sample size, we fix a moderate baseline scenario ($\VE_0 = 0.50$, $p_c = 0.10$, balanced 1:1 allocation, two-look O'Brien--Fleming design with information fractions $t_1 = 1/2$, $t_2 = 1$) and vary $n_0$ from 25 to 500.

\begin{table}[!htbp]
\centering
\caption{Empirical Type~I error (top panel) and power under $\delta = 0.30$ (bottom panel) as a function of $n_0$, the number of subjects per arm at the first look ($N_{\mathrm{sim}} = 5{,}000$, $B = 5{,}000$). Bold indicates the value closest to the nominal $\alpha = 0.025$ (top panel) or the highest power (bottom panel) among methods with acceptable Type~I error. Monte Carlo SE $\leq 0.0022$ in the Type~I panel ($\hat{p} \approx 0.025$) and $\leq 0.0071$ in the power panel ($\hat{p}(1-\hat{p})/5000$, maximised at $\hat{p} = 0.5$).}
\label{tab:vsn}
\small
\begin{tabular}{lcccc}
\toprule
$n_0$ & SPT-Boot & SPT-Perm & Wald & Score \\
\midrule
\multicolumn{5}{l}{\textit{Type~I error (nominal $\alpha = 0.025$)}} \\
\midrule
25  & 0.019 & 0.037 & 0.000 & 0.009 \\
50  & 0.017 & 0.046 & 0.001 & 0.013 \\
75  & \textbf{0.024} & 0.041 & 0.010 & 0.018 \\
100 & \textbf{0.024} & 0.036 & 0.017 & 0.022 \\
150 & \textbf{0.025} & 0.034 & 0.017 & 0.020 \\
200 & \textbf{0.023} & 0.028 & 0.017 & 0.020 \\
500 & 0.023 & \textbf{0.026} & 0.020 & 0.022 \\
\midrule
\multicolumn{5}{l}{\textit{Power ($\VE_{\mathrm{true}} = 0.80$, $\delta = 0.30$)}} \\
\midrule
25  & \textbf{0.089} & 0.153 & 0.000 & 0.043 \\
50  & \textbf{0.218} & 0.322 & 0.017 & 0.191 \\
75  & \textbf{0.328} & 0.434 & 0.166 & 0.310 \\
100 & \textbf{0.439} & 0.533 & 0.337 & 0.431 \\
150 & \textbf{0.620} & 0.680 & 0.576 & 0.614 \\
200 & 0.758 & \textbf{0.795} & 0.721 & 0.745 \\
500 & 0.992 & \textbf{0.993} & 0.991 & 0.991 \\
\bottomrule
\end{tabular}
\end{table}

Table~\ref{tab:vsn} reveals several important trends. First, the SPT-Boot converges to the nominal Type~I error level from below, achieving $0.024$ by $n_0 = 75$ and stabilizing near $0.023$--$0.025$ for $n_0 \geq 100$. The SPT-Perm converges from above, but even at $n_0 = 500$ remains slightly above nominal ($0.026$). The Wald test is extremely conservative at small sample sizes ($0.000$ at $n_0 = 25$) and converges to nominal slowly. The score test shows intermediate behavior, reaching $0.022$ by $n_0 = 500$.

In power, among methods with acceptable Type~I error, the SPT-Boot has the highest power at small to moderate sample sizes ($n_0 \leq 150$). At $n_0 = 75$, the SPT-Boot achieves power $0.328$ versus $0.166$ for the Wald test and $0.310$ for the score test. At larger sample sizes ($n_0 \geq 200$), the SPT-Perm's Type~I error comes within the acceptable range, and it then achieves the highest power ($0.795$ at $n_0 = 200$ versus $0.758$ for the SPT-Boot). By $n_0 = 500$, all methods converge to near-unity power ($0.991$--$0.993$).

Line plots of Type~I error and power as functions of $n_0$, displaying the same numbers visually, are deferred to Appendix~\ref{app:figures}.

\section{Application: Pfizer--BioNTech COVID-19 Vaccine Trial}
\label{sec:realdata}

We illustrate all four methods using published aggregate counts from the Pfizer--BioNTech BNT162b2 COVID-19 vaccine trial \citep{polack2020safety}. The trial enrolled $21{,}669$ vaccine recipients and $21{,}686$ placebo recipients, observing $8$ and $162$ infections in the two arms, respectively, for an estimated vaccine efficacy of $\widehat{\VE} = 1 - (8/21{,}669)/(162/21{,}686) = 0.951$ (95.1\%).

Because the actual interim counts and denominators from the trial's regulatory analysis are not publicly available, we construct an illustrative two-look split of the final aggregate counts, testing $H_0\colon \VE \leq 0.30$ (the regulatory threshold) using information fractions $(1/2, 1)$ and allocating approximately half the events to the interim analysis. The SPT-Perm and SPT-Boot each use $B = 10{,}000$ paths for precise $p$-value estimation. This re-analysis is intended to demonstrate the mechanics of both methods on real data, not to reproduce the trial's original monitoring rule.

\begin{table}[!htbp]
\centering
\caption{Pfizer--BioNTech BNT162b2 trial analysis under two efficacy thresholds. Two-look design with OBF boundaries. SPT-Perm and SPT-Boot use $B = 10{,}000$ paths. All methods reject decisively at both thresholds.}

\small
\begin{tabular}{lcccc}
\toprule
& \multicolumn{2}{c}{$H_0\colon \VE \leq 0.30$ ($q = 0.70$)} & \multicolumn{2}{c}{$H_0\colon \VE \leq 0.70$ ($q = 0.30$)} \\
\cmidrule(lr){2-3} \cmidrule(lr){4-5}
Method & Statistic & Decision & Statistic & Decision \\
\midrule
SPT-Boot & $p < 0.0001$ ($S = 11.31$) & Reject & $p < 0.0001$ ($S = 8.56$) & Reject \\
SPT-Perm & $p < 0.0001$ ($S = 11.31$) & Reject & $p < 0.0001$ ($S = 8.56$) & Reject \\
Wald     & $Z_1 = 5.18$ ($p < 0.0001$) & Reject & $Z_1 = 3.52$ ($p = 0.0002$) & Reject \\
Score    & $Z_1 = 6.84$ ($p < 0.0001$) & Reject & $Z_1 = 4.02$ ($p < 0.0001$) & Reject \\
\bottomrule
\end{tabular}
\end{table}

All four methods reject decisively at both thresholds: the constructed first-look statistics are already overwhelming, so the resampled and asymptotic calibrations agree, even at $\VE_0 = 0.70$ where the variance ratio is $3.35$. This is the expected behaviour for any valid test in a trial this large ($N > 43{,}000$) and this efficacious ($\widehat{\VE} = 95.1\%$); the calibration differences among methods matter only at the small-to-moderate samples with stringent thresholds explored in Table~\ref{tab:type1} and Appendix~\ref{app:highve}. There, for instance at $\VE_0 = 0.80$ with $n_0 = 100$ per arm, the SPT-Perm rejects under the null at $0.146$ while the SPT-Boot holds $0.020$, so the two could easily reach different conclusions---a regime that future variant-specific booster and pediatric trials, with stringent thresholds and smaller samples, will increasingly occupy.

\section{Discussion}
\label{sec:discussion}

Building on the sequential studentized permutation test of \citet{xu2026studentized}, we have proposed a parametric bootstrap calibration for the same boundary-null, pathwise statistic. The inflation of the permutation-based SPT at high efficacy thresholds arises because the approximate exchangeability assumption breaks down once the boundary-null transformation makes the two arms strongly heteroscedastic ($\Var(U)/\Var(V) \gg 1$); a parametric bootstrap drawn under the null generates reference paths with the corresponding arm-specific variances. In simulation the SPT-Boot holds near-nominal Type~I error ($0.020$--$0.029$) across all $15$ non-degenerate null scenarios, including the high-threshold settings where the SPT-Perm reaches $0.049$--$0.068$; the high-threshold sample-size sweep (Appendix~\ref{app:highve}) is starker still, with the SPT-Perm at $0.183$ versus the SPT-Boot at $0.012$ when $\VE_0 = 0.80$ and $n_0 = 50$, and the SPT-Perm still inflated ($0.043$) at $n_0 = 500$. The primary gain is therefore in calibration. The SPT-Boot also remains competitive in power (Tables~\ref{tab:power}--\ref{tab:vsn}), with the size-adjusted analysis (Appendix~\ref{app:power}) indicating that most raw gaps reflect calibration rather than intrinsic efficiency, except for the small-sample comparison with the unstable Wald statistic. Calibration is insensitive to the resample count $B$ (Appendix~\ref{app:Bsens}).

In practice, the SPT-Boot is a natural primary candidate for vaccine-efficacy trials with pre-specified interim looks and a binary endpoint: it controls the Type~I error across the full range of allocation ratios, event rates, sample sizes, and efficacy thresholds we examined, and at the nominal cutoff it is at least as powerful as the other validly-calibrated tests in nearly every scenario, with a genuine power advantage in the regimes where finite-sample calibration is hardest---small to moderate samples ($n_0 \leq 150$), rare events ($p_c \leq 0.05$), and stringent thresholds ($\VE_0 \geq 0.7$). The Rao score test is a reasonable closed-form fallback when a resampling procedure is impractical and the sample is moderate to large; it is nearly as powerful as the SPT-Boot away from the small-sample and rare-event corners, but turns conservative there. The Wald test should be avoided whenever events are rare or samples are small, where it is badly under-powered. The permutation SPT remains attractive when one is unwilling to assume the Bernoulli model, since its validity is distribution-free, but it should be used cautiously at stringent efficacy thresholds ($\VE_0 \geq 0.7$), where its Type~I inflation persists even in large samples. Finally, the non-parametric bootstrap (Appendix~\ref{app:npboot}) is a useful robustness check that reproduces the SPT-Boot away from the sparse-event boundary, but it inherits the permutation test's fragility when an arm has very few events---its Type~I error reaches $0.058$ at $p_c = 0.02$ and degenerates entirely in the stress scenario G2---and so is not recommended as the primary analysis in rare-event trials.

Computationally the bootstrap is cheap---each path needs only $2K$ binomial draws, vectorized over all $B$ paths---so the full $27$-scenario study runs in minutes rather than the hours a comparable permutation study requires. Although we focus on vaccine efficacy, the framework extends to any sequential superiority or non-inferiority test with a ratio constraint between group parameters: a transformation that equalizes means under the null, combined with a parametric bootstrap respecting the resulting heteroscedasticity, applies equally to relative-risk testing in oncology, environmental health, and similar settings.

The principal limitation is the SPT-Boot's reliance on the Bernoulli model: where the permutation SPT is distribution-free \citep{chung2013exact}, the bootstrap presupposes binary outcomes. For the vaccine-efficacy endpoint this is exact, and any binary primary endpoint (response/non-response, success/failure) falls within scope; continuous or time-to-event endpoints would require a different generative model, though the structural principle---bootstrap calibration under the correct null heteroscedasticity---is unchanged. Because the statistic is studentized, the prepivoting theory of \citet{beran1988prepivoting} suggests the bootstrap may be second-order accurate ($\Op(n^{-1})$ versus the $O(n^{-1/2})$ of the normal approximation), and the sample-size sweep (Table~\ref{tab:vsn}) is consistent with this, but a single grid cannot identify the exponent and we leave a formal Edgeworth analysis to future work.

Future work should explore robust bootstrap variants (wild or multiplier) for non-Bernoulli outcomes, extension to time-to-event endpoints via exponential or Weibull models, integration with adaptive sample-size re-estimation at interim looks, and the Edgeworth analysis establishing formal second-order accuracy.

\section*{Acknowledgments}
The contribution by Long-Hao Xu was supported by DFG (grant number FR 3070/4-1 and FR 3070/4-2).
OpenAI Codex assisted with manuscript editing and preparation of the arXiv submission.

\section*{Data Availability}
The trial data used in Section~\ref{sec:realdata} are publicly available from \citet{polack2020safety}. Questions about the simulation and analysis code may be directed to the corresponding author.

\clearpage

\appendix
\renewcommand{\thetable}{A\arabic{table}}
\renewcommand{\theHtable}{A\arabic{table}}
\setcounter{table}{0}
\renewcommand{\thefigure}{A\arabic{figure}}
\renewcommand{\theHfigure}{A\arabic{figure}}
\setcounter{figure}{0}

\section*{Simulation Scenario Catalog and Guide}

Tables~\ref{tab:scenario_catalog} and~\ref{tab:figure_scenario_catalog} list the scenario settings used in the simulation tables and figures. Unless otherwise stated, the baseline design is balanced $1{:}1$ allocation, $p_c=0.10$, $\VE_0=0.50$, $n_0=200$ subjects per arm at the first look, two looks with information fractions $(1/2,1)$, one-sided $\alpha=0.025$, $N_{\mathrm{sim}}=5{,}000$, and $B=5{,}000$ resampling paths. For alternatives, $\delta=\VE_{\mathrm{true}}-\VE_0$. Tables~\ref{tab:simulation_table_guide} and~\ref{tab:simulation_figure_guide} then provide a reader-oriented map from each simulation question to the corresponding display; the numerical results and captions in the referenced displays remain authoritative.

{\scriptsize
\setlength{\tabcolsep}{3pt}
\begin{longtable}{@{}p{0.09\textwidth}p{0.10\textwidth}p{0.60\textwidth}p{0.15\textwidth}@{}}
\caption{Catalog of simulation scenarios and supplemental grids used in the tables.}
\label{tab:scenario_catalog}\\
\toprule
Scenario & Role & Settings & Main display(s) \\
\midrule
\endfirsthead
\toprule
Scenario & Role & Settings & Main display(s) \\
\midrule
\endhead
\bottomrule
\endfoot
A1 & Null & Allocation $1{:}1$; $p_c=0.10$; $\VE_0=\VE_{\mathrm{true}}=0.50$; $n_0=200$; two looks $t=(1/2,1)$. & Main Table~2 \\
A2 & Null & Allocation $2{:}1$; otherwise A1 settings. & Main Table~2 \\
A3 & Null & Allocation $3{:}1$; otherwise A1 settings. & Main Table~2 \\
A4 & Null & Allocation $4{:}1$; otherwise A1 settings. & Main Table~2 \\
B1 & Null & Rare-event setting: $p_c=0.02$; otherwise A1 settings. & Main Table~2 \\
B2 & Null & Low-event setting: $p_c=0.05$; otherwise A1 settings. & Main Table~2 \\
B3 & Null & Higher-event setting: $p_c=0.20$; otherwise A1 settings. & Main Table~2 \\
C1 & Null & Lower efficacy threshold: $\VE_0=\VE_{\mathrm{true}}=0.30$; otherwise A1 settings. & Main Table~2 \\
C2 & Null & High efficacy threshold: $\VE_0=\VE_{\mathrm{true}}=0.70$; otherwise A1 settings. & Main Table~2 \\
C3 & Null & Stringent efficacy threshold: $\VE_0=\VE_{\mathrm{true}}=0.80$; otherwise A1 settings. & Main Table~2 \\
D1 & Null & Small early look: $n_0=25$; two looks $t=(1/4,1)$; otherwise A1 settings. & Main Table~2 \\
D2 & Null & Small early look: $n_0=50$; two looks $t=(1/4,1)$; otherwise A1 settings. & Main Table~2 \\
D3 & Null & Small early look: $n_0=25$; two looks $t=(1/3,1)$; otherwise A1 settings. & Main Table~2 \\
E1 & Alternative & Baseline alternative with $\VE_{\mathrm{true}}=0.55$ ($\delta=0.05$); otherwise A1 settings. & Main Table~3 \\
E2 & Alternative & Baseline alternative with $\VE_{\mathrm{true}}=0.60$ ($\delta=0.10$); otherwise A1 settings. & Main Table~3 \\
E3 & Alternative & Baseline alternative with $\VE_{\mathrm{true}}=0.65$ ($\delta=0.15$); otherwise A1 settings. & Main Table~3 \\
E4 & Alternative & Allocation $2{:}1$; $\VE_{\mathrm{true}}=0.60$ ($\delta=0.10$); otherwise A1 settings. & Main Table~3 \\
E5 & Alternative & Allocation $3{:}1$; $\VE_{\mathrm{true}}=0.60$ ($\delta=0.10$); otherwise A1 settings. & Main Table~3 \\
E6 & Alternative & Rare-event alternative: $p_c=0.05$; $\VE_{\mathrm{true}}=0.60$ ($\delta=0.10$); otherwise A1 settings. & Main Table~3 \\
E7 & Alternative & High-threshold alternative: $\VE_0=0.70$, $\VE_{\mathrm{true}}=0.80$ ($\delta=0.10$); otherwise A1 settings. & Main Table~3 \\
F1 & Null & Three-look design: $K=3$; $t=(1/3,2/3,1)$; $n_0=100$; $\VE_0=\VE_{\mathrm{true}}=0.50$. & Main Table~2 \\
F2 & Alternative & Three-look design as in F1; $\VE_{\mathrm{true}}=0.60$ ($\delta=0.10$). & Main Table~3 \\
G1 & Null stress & Allocation $3{:}1$; $p_c=0.05$; $n_0=50$; $\VE_0=\VE_{\mathrm{true}}=0.50$; two looks. & Main Table~2 \\
G2 & Null stress & $p_c=0.02$; $\VE_0=\VE_{\mathrm{true}}=0.80$; $n_0=100$; balanced two-look design. & Main Table~2 \\
G3 & Alternative stress & Allocation $3{:}1$; $p_c=0.05$; $n_0=50$; $\VE_0=0.50$, $\VE_{\mathrm{true}}=0.60$ ($\delta=0.10$); two looks. & Main Table~3 \\
H1 & Alternative & Larger sample and effect: $n_0=500$; $\VE_0=0.50$, $\VE_{\mathrm{true}}=0.70$ ($\delta=0.20$); otherwise A1 settings. & Main Table~3 \\
H2 & Alternative & Larger effect: $n_0=200$; $\VE_0=0.50$, $\VE_{\mathrm{true}}=0.80$ ($\delta=0.30$); otherwise A1 settings. & Main Table~3 \\
I1 & Alternative & Baseline design with $\VE_{\mathrm{true}}=0.70$ ($\delta=0.20$). & Main Table~3 \\
I2 & Alternative & Baseline design with $\VE_{\mathrm{true}}=0.75$ ($\delta=0.25$). & Main Table~3 \\
I3 & Alternative & Baseline design with $\VE_{\mathrm{true}}=0.90$ ($\delta=0.40$). & Main Table~3 \\
J1 & Alternative & Adequately powered baseline design: $n_0=400$, $\delta=0.25$ ($\VE_{\mathrm{true}}=0.75$). & Main Table~3 \\
J2 & Alternative & Adequately powered baseline design: $n_0=500$, $\delta=0.25$ ($\VE_{\mathrm{true}}=0.75$). & Main Table~3 \\
J3 & Alternative & High-event adequately powered design: $p_c=0.20$, $n_0=300$, $\delta=0.20$ ($\VE_{\mathrm{true}}=0.70$). & Main Table~3 \\
J4 & Alternative & Imbalanced adequately powered design: allocation $2{:}1$, $n_0=400$, $\delta=0.25$ ($\VE_{\mathrm{true}}=0.75$). & Main Table~3 \\
J5 & Alternative & Three-look adequately powered design: $K=3$, $t=(1/3,2/3,1)$, $n_0=300$, $\delta=0.25$ ($\VE_{\mathrm{true}}=0.75$). & Main Table~3 \\
J6 & Alternative & Adequately powered baseline design: $n_0=300$, $\delta=0.30$ ($\VE_{\mathrm{true}}=0.80$). & Main Table~3 \\
Baseline power curve & Alternative grid & Baseline design with $\delta \in \{0.05,0.10,0.15,0.20,0.25,0.30,0.35,0.40\}$. & Table~\ref{tab:powercurve} \\
Baseline sample-size sweep & Null/alt grid & $n_0 \in \{25,50,75,100,150,200,500\}$ under the baseline null and under $\VE_{\mathrm{true}}=0.80$ ($\delta=0.30$). & Main Table~4 \\
Size-adjusted scenarios & Alternative grid & Seven alternatives recalibrated to exact $\alpha=0.025$: baseline, rare events, high threshold at $n_0=200$ and $100$, larger effect, and small-sample $n_0=50$ and $25$. & Table~\ref{tab:sizeadj} \\
High-threshold sweeps & Null/alt grid & $\VE_0=0.70$ or $0.80$, $n_0 \in \{25,50,75,100,150,200,500\}$, baseline $p_c=0.10$; null and $\delta=0.10$ alternatives. & Tables~\ref{tab:highve70}--\ref{tab:highve80} \\
Pocock sensitivity & Null/alt grid & Core scenarios A--H reanalyzed with Pocock-shaped monitoring boundaries. & Tables~\ref{tab:pocock_type1}--\ref{tab:pocock_power} \\
NPBoot comparison & Null/alt grid & Core scenarios A--H reanalyzed with the non-parametric bootstrap comparator. & Tables~\ref{tab:np_type1}--\ref{tab:np_power} \\
Bootstrap-$B$ sensitivity & Null grid & Baseline null with $B \in \{500,1000,2000,5000,10000\}$. & Table~\ref{tab:Bsens} \\
\end{longtable}
}

{\scriptsize
\setlength{\tabcolsep}{3pt}
\begin{longtable}{@{}p{0.15\textwidth}p{0.64\textwidth}p{0.15\textwidth}@{}}
\caption{Catalog of simulation figures and the scenarios plotted.}
\label{tab:figure_scenario_catalog}\\
\toprule
Figure/panel & Scenario settings plotted & Data source \\
\midrule
\endfirsthead
\toprule
Figure/panel & Scenario settings plotted & Data source \\
\midrule
\endhead
\bottomrule
\endfoot
Main Figure~1(a) & Type~I error by event rate for the balanced baseline null: $p_c \in \{0.02,0.05,0.10,0.15,0.20\}$, $\VE_0=\VE_{\mathrm{true}}=0.50$, $n_0=200$, two looks. These include B1, B2, A1, B3, plus the additional $p_c=0.15$ sweep point. & Event-rate null sweep \\
Main Figure~1(b) & Power by event rate under the same balanced two-look design: $p_c \in \{0.02,0.05,0.10,0.15,0.20\}$, $\VE_0=0.50$, $\VE_{\mathrm{true}}=0.70$ ($\delta=0.20$), $n_0=200$. & Event-rate power sweep \\
Main Figure~1(c) & Baseline power curve: $\delta \in \{0.05,0.10,0.15,0.20,0.25,0.30,0.35,0.40\}$ at $\VE_0=0.50$, $p_c=0.10$, balanced allocation, $n_0=200$, two looks. & Table~\ref{tab:powercurve} \\
Main Figure~1(d) & Power by sample size: $n_0 \in \{25,50,75,100,150,200,500\}$ at $\VE_0=0.50$, $\VE_{\mathrm{true}}=0.80$ ($\delta=0.30$), $p_c=0.10$, balanced allocation, two looks. & Main Table~4 \\
Figure~\ref{fig:power_all} & Core alternative scenarios E1, E2, E3, E4, E5, E6, E7, F2, G3, H1, and H2. & Main Table~3 \\
Figure~\ref{fig:type1_all} & Core null scenarios A1, A2, A3, A4, B1, B2, B3, C1, C2, C3, D1, D2, D3, F1, G1, and G2. & Main Table~2 \\
Figure~\ref{fig:type1_vsn} & Baseline sample-size sweep under the null: $n_0 \in \{25,50,75,100,150,200,500\}$, $\VE_0=\VE_{\mathrm{true}}=0.50$, $p_c=0.10$, balanced allocation, two looks. & Main Table~4 \\
Figure~\ref{fig:power_vsn} & Baseline sample-size sweep under $\VE_{\mathrm{true}}=0.80$ ($\delta=0.30$): $n_0 \in \{25,50,75,100,150,200,500\}$, $\VE_0=0.50$, $p_c=0.10$, balanced allocation, two looks. & Main Table~4 \\
\end{longtable}
}

\begin{table}[!htbp]
\centering
\small
\caption{Guide to simulation tables in the main paper and appendices.}
\label{tab:simulation_table_guide}
\begin{tabular}{p{0.23\textwidth}p{0.30\textwidth}p{0.38\textwidth}}
\toprule
Display & Scenario family & Reader question answered \\
\midrule
Main Table~2 & Core null scenarios A--D, F, and G & Does each method control one-sided Type~I error under allocation imbalance, rare events, high efficacy thresholds, small samples, and three looks? \\
Main Table~3 & Core alternatives E--H plus larger-effect blocks I and J & How much raw power is obtained under local, high-power, and practically powered alternatives? \\
Main Table~4 & Baseline sample-size sweep over $n_0$ & How do Type~I error and power change as first-look sample size increases? \\
Table~\ref{tab:pocock_type1} & Null scenarios under Pocock boundaries & Is SPT-Boot calibration sensitive to replacing OBF-shaped monitoring by Pocock-shaped monitoring? \\
Table~\ref{tab:pocock_power} & Alternative scenarios under Pocock boundaries & Is the relative power ordering preserved under Pocock boundaries? \\
Table~\ref{tab:powercurve} & Baseline effect-size grid, $\delta=0.05$--$0.40$ & What power curve underlies main-text Figure~1(c)? \\
Table~\ref{tab:sizeadj} & Selected alternatives after exact size adjustment & Are raw power differences mainly caused by different achieved Type~I error rates? \\
Tables~\ref{tab:highve70}--\ref{tab:highve80} & High-threshold sample-size sweeps, $\VE_0=0.70$ and $0.80$ & How severe is permutation inflation at stringent efficacy thresholds? \\
Table~\ref{tab:Bsens} & Bootstrap resample count $B$ & Is SPT-Boot calibration stable as $B$ changes? \\
Tables~\ref{tab:np_type1}--\ref{tab:np_power} & Parametric vs non-parametric bootstrap & When does SPT-NPBoot track SPT-Boot, and when does it become unstable? \\
\bottomrule
\end{tabular}
\end{table}

\begin{table}[!htbp]
\centering
\small
\caption{Guide to simulation figures in the main paper and appendices.}
\label{tab:simulation_figure_guide}
\begin{tabular}{p{0.23\textwidth}p{0.30\textwidth}p{0.38\textwidth}}
\toprule
Display & Scenario family & Reader question answered \\
\midrule
Main Figure~1(a) & Type~I error by control event rate $p_c$ & Where is SPT-Boot's calibration advantage most visible? \\
Main Figure~1(b) & Power by $p_c$ at $\delta=0.20$ & How do raw power comparisons vary as events become rarer or more common? \\
Main Figure~1(c) & Baseline power curve by $\delta$ & At what effect sizes does the baseline design become well powered? \\
Main Figure~1(d) & Power by first-look sample size $n_0$ & How quickly does power approach one as sample size increases? \\
Figure~\ref{fig:power_all} & All 11 core alternative scenarios & How do the methods compare visually across the main alternative scenarios? \\
Figure~\ref{fig:type1_all} & All 16 core null scenarios & Which null scenarios drive the calibration differences? \\
Figure~\ref{fig:type1_vsn} & Sample-size sweep under the null & How do Type~I error curves converge with increasing $n_0$? \\
Figure~\ref{fig:power_vsn} & Sample-size sweep under $\delta=0.30$ & How do power curves converge with increasing $n_0$? \\
\bottomrule
\end{tabular}
\end{table}

\clearpage

\section{Proof Details}
\label{app:proofs}

Throughout this appendix we work under the boundary null $p_v = q\,p_c$ unless otherwise noted, with regularity Condition~\ref{cond:regularity} of the main paper in force; the extension over the composite null $\VE \leq \VE_0$ follows from the Remark after Theorem~\ref{thm:level}. We write $\sigma_U^2 = p_c(1 - q\,p_c)/q$ and $\sigma_V^2 = p_c(1 - p_c)$ for the boundary-null variances of $U_i = X_i/q$ and $V_j = Y_j$, and use a star superscript for bootstrap quantities.

\subsection{Proof of Theorem~\ref{thm:mle} (Exact constrained MLE)}

The constrained log-likelihood
\[
\ell(p_c) = \sum_{i=1}^{n_v} \bigl[X_i \log(q\,p_c) + (1 - X_i)\log(1 - q\,p_c)\bigr] + \sum_{j=1}^{n_c}\bigl[Y_j \log(p_c) + (1 - Y_j)\log(1 - p_c)\bigr]
\]
is strictly concave on $(0,1)$. After clearing denominators the score equation $\ell'(p_c) = 0$ becomes a quadratic in $p_c$. With probability tending to one this quadratic has a unique interior root, which is the maximizer and hence the exact MLE $\hat{p}_c^{\mathrm{ex}}$. On the event that no interior root exists, the MLE is taken at the appropriate endpoint by convention; this event has probability $o(1)$ under Condition~\ref{cond:regularity}, so the boundary cases do not affect the asymptotic statements below. Standard regular-MLE theory \citep[Chapter~5]{vaart1998asymptotic} gives $\hat{p}_c^{\mathrm{ex}} \pconv p_c$ and
$\sqrt{N}(\hat{p}_c^{\mathrm{ex}} - p_c) \dconv N(0, \sigma_{\mathrm{ex}}^2)$
where $\sigma_{\mathrm{ex}}^2 = [I(p_c)/N]^{-1}$ and the expected per-observation Fisher information is
\[
\frac{I(p_c)}{N} = \frac{n_v}{N} \cdot \frac{q}{p_c(1 - q\,p_c)} + \frac{n_c}{N} \cdot \frac{1}{p_c(1 - p_c)} \to \frac{\lambda\,q}{p_c(1-q\,p_c)} + \frac{1-\lambda}{p_c(1-p_c)}
\]
by Condition~\ref{cond:regularity}(i).

For the linearized estimator $\tilde{p}_c = (\sum_i X_i + \sum_j Y_j)/(q\,n_v + n_c)$: by the law of large numbers $\sum_i X_i / n_v \pconv q\,p_c$ and $\sum_j Y_j / n_c \pconv p_c$, so $\tilde{p}_c \pconv p_c$. Writing
\[
\sqrt{N}(\tilde{p}_c - p_c) = \frac{1}{q\lambda + 1 - \lambda + o(1)} \cdot \frac{1}{\sqrt{N}} \Bigl[\sum_i (X_i - q\,p_c) + \sum_j (Y_j - p_c)\Bigr]
\]
and applying the CLT to the bracketed centered sum gives $\sqrt{N}(\tilde{p}_c - p_c) \dconv N(0, \sigma_{\mathrm{lin}}^2)$ with $\sigma_{\mathrm{lin}}^2 = [\lambda q\,p_c(1-q\,p_c) + (1-\lambda)p_c(1-p_c)]/(q\lambda + 1 - \lambda)^2$. The Cram\'er--Rao lower bound applied to the regular MLE family gives $\sigma_{\mathrm{lin}}^2 \geq \sigma_{\mathrm{ex}}^2$. \qed

\subsection{Proof of Theorem~\ref{thm:normality} (Asymptotic normality of \texorpdfstring{$T_k$}{T(k)})}

Under the boundary null, $\bar{U}_k - p_c$ is the mean of $n_{v,k}$ iid centered variables with variance $\sigma_U^2$, and likewise $\bar{V}_k - p_c$ for the control arm. By Condition~\ref{cond:regularity}(iv), $n_{v,k}/n_v \to t_k$ and $n_v/N \to \lambda$, so $n_{v,k}/N \to \lambda t_k$; similarly $n_{c,k}/N \to (1-\lambda)t_k$. Applying the CLT to each arm and using independence across arms gives
\[
\sqrt{N}\,(\bar{V}_k - \bar{U}_k) \dconv N\!\left(0,\; \frac{\sigma_U^2}{\lambda t_k} + \frac{\sigma_V^2}{(1-\lambda)t_k}\right).
\]
By the law of large numbers $s_{U,k}^2 \pconv \sigma_U^2$ and $s_{V,k}^2 \pconv \sigma_V^2$, hence the scaled standard error satisfies
\[
\sqrt{N}\,\sqrt{\frac{s_{U,k}^2}{n_{v,k}} + \frac{s_{V,k}^2}{n_{c,k}}} = \sqrt{\frac{s_{U,k}^2}{n_{v,k}/N} + \frac{s_{V,k}^2}{n_{c,k}/N}} \pconv \sqrt{\frac{\sigma_U^2}{\lambda t_k} + \frac{\sigma_V^2}{(1-\lambda)t_k}}.
\]
Slutsky's theorem then yields $T_k = \sqrt{N}(\bar{V}_k - \bar{U}_k)/[\sqrt{N}\cdot\mathrm{SE}_k] \dconv N(0,1)$. \qed

\subsection{Proof of Theorem~\ref{thm:single_perm} (Permutation consistency)}

Part~(i), the single-look statement, is the studentized two-sample permutation theorem of \citet{chung2013exact}, specialised to the boundary-null reparametrization $U_i = X_i/q$, $V_j = Y_j$, which equalises the arm means under $p_v = q\,p_c$. The studentization makes the permutation distribution insensitive to the heteroscedasticity introduced by that reparametrization. Part~(ii), the joint multi-look statement, follows from \citet[Theorem~\ref{thm:single_perm}]{xu2026studentized}, who establish the group-sequential extension of Chung--Romano under stage-wise permutation; see also \citet{janssen1997studentized} and \citet{pauly2015asymptotic} for the underlying machinery. \qed

\subsection{Proof of Theorem~\ref{thm:single_boot} (Single-look bootstrap consistency)}

Conditional on the data, the bootstrap draws $X_i^* \overset{\mathrm{iid}}{\sim} \mathrm{Bernoulli}(q\hat{p}_c)$ and $Y_j^* \overset{\mathrm{iid}}{\sim} \mathrm{Bernoulli}(\hat{p}_c)$ are mutually independent. Set $U_i^* = X_i^*/q$, $V_j^* = Y_j^*$. The conditional means are equal:
$\E^*[U_i^*] = \hat{p}_c = \E^*[V_j^*]$.
The conditional variances are $\sigma_{U,*}^2 = \hat{p}_c(1 - q\hat{p}_c)/q$ and $\sigma_{V,*}^2 = \hat{p}_c(1 - \hat{p}_c)$. By $\hat{p}_c \pconv p_c$ and continuity, $\sigma_{U,*}^2 \pconv \sigma_U^2$ and $\sigma_{V,*}^2 \pconv \sigma_V^2$. The bootstrap variates are uniformly bounded (by $1/q$ and $1$), so the conditional Lindeberg condition holds. Repeating the scaled-CLT-and-Slutsky argument from the proof of Theorem~\ref{thm:normality} (in the bootstrap conditional measure) gives
\[
T_k^* \dconv N(0, 1) \quad \text{in } \Prob^*.
\]
Both $T_k^*$ in $\Prob^*$ and $T_k$ in $\Prob_0$ converge weakly to the same continuous limit, so P\'olya's theorem upgrades pointwise convergence of CDFs to uniform convergence: $\sup_x |\Prob^*(T_k^* \leq x) - \Prob_0(T_k \leq x)| \pconv 0$. \qed

\subsection{Proof of Theorem~\ref{thm:joint_boot} (Joint multi-look bootstrap consistency)}

We first establish the joint limit of $\mathbf{T} = (T_1, \ldots, T_K)$ under the boundary null. Let $\Delta\bar{V}_l$ and $\Delta\bar{U}_l$ denote the stage-$l$ contributions to $\bar{V}_k$ and $\bar{U}_k$ (sums over the new subjects accruing between looks $l-1$ and $l$, normalized by $n_{c,k}^{\mathrm{stage}}$ and $n_{v,k}^{\mathrm{stage}}$). Stage increments are independent both in the real trial and in the bootstrap.

Define the scaled stage-$l$ standardized difference
\[
Z_l = \frac{\sqrt{N(t_l - t_{l-1})}\,(\bar{V}^{\mathrm{stage}}_l - \bar{U}^{\mathrm{stage}}_l)}{\sqrt{\sigma_U^2/\lambda + \sigma_V^2/(1-\lambda)}},
\]
with $t_0 = 0$. By the CLT, $Z_l \dconv N(0,1)$ marginally, and stages are independent so $(Z_1, \ldots, Z_K) \dconv N(0, I_K)$ jointly. The cumulative scaled statistic $\sqrt{N\,t_k}(\bar{V}_k - \bar{U}_k)$ is a deterministic linear combination of the $Z_l$:
\[
\sqrt{N\,t_k}(\bar{V}_k - \bar{U}_k) = \sqrt{\frac{\sigma_U^2}{\lambda} + \frac{\sigma_V^2}{1-\lambda}} \cdot \frac{1}{\sqrt{t_k}} \sum_{l=1}^{k} \sqrt{t_l - t_{l-1}}\,Z_l + o_p(1).
\]
The right-hand side, viewed as a vector in $k$, has covariance structure $\Cov(\cdot, \cdot)$ matching that of $(W(t_k)/\sqrt{t_k}: k = 1, \ldots, K)$ for a standard Brownian motion $W$; in particular $\Cov(T_j, T_k) = \sqrt{t_j/t_k}$ for $j \leq k$. Applying the joint Slutsky argument of Theorem~\ref{thm:normality} to each cumulative coordinate gives $\mathbf{T} \dconv \mathbf{Z}$, where $\mathbf{Z} \sim N(\mathbf{0}, \boldsymbol{\Sigma})$ with $\Sigma_{jk} = \sqrt{t_{j \wedge k}/t_{j \vee k}}$.

For the bootstrap: replace $\sigma_U, \sigma_V$ with their bootstrap-conditional analogs $\sigma_{U,*}, \sigma_{V,*}$ and observed data with bootstrap data. Since $\sigma_{U,*} \pconv \sigma_U$ and $\sigma_{V,*} \pconv \sigma_V$, and the bootstrap preserves stage independence by construction, the same Cram\'er--Wold and Slutsky arguments give $\mathbf{T}^* \dconv \mathbf{Z}$ in $\Prob^*$ for the same limit $\mathbf{Z}$. Convergence in the bounded Lipschitz metric on $\Rn^K$ is equivalent to weak convergence \citep[Theorem~\ref{thm:mle}.12.4]{vaart1998asymptotic}, so $d_{\mathrm{BL}}(\mathcal{L}^*(\mathbf{T}^*),\,\mathcal{L}(\mathbf{T})) \pconv 0$. \qed

\subsection{Proof of Theorem~\ref{thm:level} (Asymptotic level control)}

Let $g(\mathbf{x}) = \max_k\{x_k \sqrt{t_k}\}$. Under the boundary null and Condition~\ref{cond:regularity}, Theorem~\ref{thm:joint_boot} gives $\mathbf{T} \dconv \mathbf{Z} \sim N(\mathbf{0}, \boldsymbol{\Sigma})$. The covariance $\boldsymbol{\Sigma}$ is the correlation matrix of $(W(t_k)/\sqrt{t_k})_{k=1}^K$ for a standard Brownian motion $W$; its Cholesky factorization yields
\[
\det \boldsymbol{\Sigma} = \prod_{k=2}^{K} \bigl(1 - t_{k-1}/t_k\bigr) > 0,
\]
so $\boldsymbol{\Sigma}$ is positive definite and $\mathbf{Z}$ has a strictly positive continuous joint density $\phi_{\boldsymbol{\Sigma}}$ on $\Rn^K$. By the continuous mapping theorem, $S = g(\mathbf{T}) \dconv g(\mathbf{Z})$. Denote the limiting CDF $F_S(x) = \Prob(g(\mathbf{Z}) \leq x)$.

\emph{Continuity of $F_S$.} For any $x \in \Rn$, the level set
\[
\{\mathbf{z} \in \Rn^K : g(\mathbf{z}) = x\} \subseteq \bigcup_{k=1}^{K} \{\mathbf{z} : z_k\sqrt{t_k} = x\}
\]
is a finite union of $(K-1)$-dimensional hyperplanes in $\Rn^K$, each of Lebesgue measure zero. Since $\mathbf{Z}$ has a continuous density, the level set has zero $\Prob$-mass, hence $F_S$ has no atoms; equivalently $F_S$ is continuous. It follows that $F_S(g(\mathbf{Z})) \sim \mathrm{Uniform}(0,1)$ exactly.

\emph{Bootstrap consistency.} Theorem~\ref{thm:joint_boot} combined with continuous mapping gives $\sup_x|F_{S^*}(x) - F_S(x)| \pconv 0$, where $F_{S^*}$ is the conditional CDF of $S^*$ given the data. The ideal $p$-value $\hat{p}_\infty = 1 - F_{S^*}(S_{\mathrm{obs}})$ then satisfies
\[
\hat{p}_\infty = \bigl[1 - F_S(S_{\mathrm{obs}})\bigr] + \bigl[F_S(S_{\mathrm{obs}}) - F_{S^*}(S_{\mathrm{obs}})\bigr] \dconv 1 - F_S(g(\mathbf{Z})) \sim \mathrm{Uniform}(0,1)
\]
since the second bracketed term is $\op(1)$ uniformly. Therefore $\Prob(\hat{p}_\infty \leq \alpha) \to \alpha$ at the boundary null.

\emph{Strict-interior conservatism.} As detailed in the Remark following Theorem~\ref{thm:level} of the main paper, at any fixed $\VE < \VE_0$ the numerator of $T_k$ has mean of order $-\sqrt{N}$ after scaling, the scaled standard error converges to a positive constant, so $T_k \pconv -\infty$, $S \pconv -\infty$, and $\Prob_{\VE}(\hat{p}_\infty \leq \alpha) \to 0$, giving part~(ii).

\emph{Supremum attained at the boundary (fixed $p_c$).} Fix $p_c \in (0,1)$ throughout. The pointwise statements (i) and (ii) leave uncontrolled sequences approaching the boundary at rate $N^{-1/2}$. Consider $p_v^{(N)} = q\,p_c + h_N/\sqrt{N}$ with $h_N \geq 0$; we handle $h_N \to h \in [0, \infty)$ first, then the $h_N \to \infty$ case directly.

By direct calculation, $\E^{(N)}[U_i - V_j] = h_N/(q\sqrt{N})$ and the per-arm variances of $U_i$ and $V_j$ converge to the boundary-null values $\sigma_U^2$ and $\sigma_V^2$ (since $p_v^{(N)} \to q\,p_c$). The same Cram\'er--Wold and Slutsky steps as in the proof of Theorem~\ref{thm:joint_boot} (run under $p_v^{(N)}$ instead of the boundary null) give the joint limit
\[
\mathbf{T}^{(N)} \dconv \mathbf{Z} - \mathbf{c}\,h, \qquad \mathbf{Z} \sim N(\mathbf{0}, \boldsymbol{\Sigma}),
\]
where $c_k = 1/[q \sqrt{\sigma_U^2/(\lambda t_k) + \sigma_V^2/((1-\lambda)t_k)}] > 0$ and $\boldsymbol{\Sigma}$ is the same Brownian correlation matrix as at the boundary. The constrained MLE $\hat{p}_c$ remains $\sqrt{N}$-consistent for $p_c$ under $p_v^{(N)}$ (the $O(N^{-1/2})$ local shift contributes only an $O(1)$ term to $\sqrt{N}(\hat{p}_c - p_c)$), so the bootstrap CDF $F_{S^*}$ still satisfies $\sup_x|F_{S^*}(x) - F_S(x)| \pconv 0$, with $F_S$ the boundary-null CDF of $g(\mathbf{Z})$ as derived above.

The map $g(\mathbf{z}) = \max_k\{z_k \sqrt{t_k}\}$ is non-decreasing in each coordinate (since $\sqrt{t_k} > 0$). Therefore for any $h \geq 0$ and $\mathbf{c} > 0$ componentwise, $g(\mathbf{Z} - \mathbf{c}\,h) \leq g(\mathbf{Z})$ almost surely, hence
\[
\Prob\bigl(g(\mathbf{Z} - \mathbf{c}\,h) \geq F_S^{-1}(1-\alpha)\bigr) \leq \Prob\bigl(g(\mathbf{Z}) \geq F_S^{-1}(1-\alpha)\bigr) = \alpha,
\]
with equality at $h = 0$. Combining with the bootstrap CDF convergence yields
\[
\Prob_{p_v^{(N)}}(\hat{p}_\infty \leq \alpha) \to \Prob\bigl(g(\mathbf{Z} - \mathbf{c}\,h) \geq F_S^{-1}(1-\alpha)\bigr) \leq \alpha.
\]

The above bound holds along any local sequence with bounded $h_N$. For $h_N \to \infty$, we argue directly: $\sqrt{N\,t_k}\,\E^{(N)}[\bar{V}_k - \bar{U}_k] = -h_N\sqrt{t_k}/q \to -\infty$, and the variance of $T_k$ remains bounded, so $T_k \pconv -\infty$ and $S \pconv -\infty$ under $p_v^{(N)}$; combined with bootstrap CDF convergence to $F_S$ (which has finite right tail), this gives $\Prob_{p_v^{(N)}}(\hat{p}_\infty \leq \alpha) \to 0$. Therefore, for each fixed $p_c \in (0,1)$,
\[
\limsup_N\, \sup_{p_v \geq q\,p_c} \Prob_{p_v,\,p_c}(\hat{p}_\infty \leq \alpha) = \alpha,
\]
attained along the boundary $p_v = q\,p_c$. \qed

\subsection{Proof of Theorem~\ref{thm:power} (Power consistency)}

Under $H_1\colon \VE = \VE_1 > \VE_0$, $p_v = (1 - \VE_1)p_c < q\,p_c$, so
\[
\E[\bar{V}_k - \bar{U}_k] = p_c - \frac{p_v}{q} = p_c\,\Bigl(1 - \frac{1 - \VE_1}{q}\Bigr) > 0.
\]
By the law of large numbers,
\[
\bar{V}_k - \bar{U}_k \pconv p_c(1 - (1-\VE_1)/q) > 0.
\]
The scaled SE $\sqrt{N\,(s_{U,k}^2/n_{v,k} + s_{V,k}^2/n_{c,k})}$ converges in probability to a positive constant (with $s_{U,k}^2$ now estimating the variance under the alternative, $p_v(1-p_v)/q^2$). Hence $T_k \pconv +\infty$ at rate $\sqrt{N}$ and $S_{\mathrm{obs}} \pconv +\infty$.

For the bootstrap side: under $H_1$, $\hat{p}_c$ converges to a pseudo-true value $\bar{p}_c \neq p_c$, but $\hat{p}_c$ is still $\sqrt{N}$-consistent for $\bar{p}_c$. The bootstrap draws Bernoulli observations whose means match under the bootstrap-null model, so the bootstrap $T_k^*$ remains asymptotically standard normal in $\Prob^*$ (by the argument of Theorem~\ref{thm:single_boot} applied with $\bar{p}_c$ in place of $p_c$). Hence $S^*$ remains tight conditional on the data, $F_{S^*}$ converges to a (data-independent) limit CDF $F^\sharp$ with $F^\sharp(x) \to 1$ as $x \to \infty$, and $\hat{p}_\infty = 1 - F_{S^*}(S_{\mathrm{obs}}) \pconv 0$ because $S_{\mathrm{obs}} \pconv +\infty$ while $S^* = O_{p^*}(1)$. The test rejects with probability tending to~$1$. \qed

\section{Sensitivity Analysis: OBF vs.\ Pocock Boundaries}
\label{app:pocock}

All main-text results use O'Brien--Fleming (OBF) spending boundaries. Here we
repeat the analysis under Pocock boundaries to assess sensitivity. Pocock
boundaries spend the Type~I error more evenly across looks, yielding flatter
critical values and a higher probability of crossing at earlier looks under~$H_1$.

Table~\ref{tab:pocock_type1} reports the one-sided empirical Type~I error
($\alpha=0.025$) for the three methods with Pocock implementations (SPT-Boot, Wald, and Score) under Pocock boundaries. The SPT-Boot
remains well-calibrated across all scenarios, with rejection rates between
$0.000$ and $0.028$, comparable to its OBF performance. Notably, the Wald and
score tests become markedly conservative under Pocock boundaries when samples
are small or event rates are low (e.g., B1, D1, D3), with Wald rejection rates
dropping to $0.000$. The SPT-Boot avoids this conservatism by construction.

\begin{table}[!htbp]
\centering
\footnotesize
\caption{Empirical Type~I error under Pocock boundaries ($\alpha = 0.025$, $5{,}000$ replications). Bold indicates the value closest to the nominal level, with ties bolded. MC SE $\approx 0.002$.}
\label{tab:pocock_type1}
\begin{tabular}{llccc}
\hline
Scenario & Key feature & SPT-Boot & Wald & Score \\
\hline
A1 & Balanced, baseline       & \textbf{0.027} & 0.017 & \textbf{0.023} \\
A2 & 2:1 allocation           & \textbf{0.025} & 0.024 & 0.026 \\
A3 & 3:1 allocation           & 0.023 & 0.024 & \textbf{0.025} \\
A4 & 4:1 allocation           & \textbf{0.026} & 0.027 & 0.027 \\
B1 & $p_c = 0.02$             & \textbf{0.022} & 0.000 & 0.009 \\
B2 & $p_c = 0.05$             & \textbf{0.024} & 0.008 & 0.017 \\
B3 & $p_c = 0.20$             & \textbf{0.025} & 0.019 & 0.022 \\
C1 & $\mathrm{VE}_0 = 0.30$   & 0.028 & 0.022 & \textbf{0.027} \\
C2 & $\mathrm{VE}_0 = 0.70$   & \textbf{0.022} & 0.005 & 0.013 \\
C3 & $\mathrm{VE}_0 = 0.80$   & \textbf{0.022} & 0.003 & 0.010 \\
D1 & $n_0 = 25$               & \textbf{0.021} & 0.000 & 0.008 \\
D2 & $n_0 = 50$               & \textbf{0.024} & 0.006 & 0.012 \\
D3 & $n_0 = 25$, early timing & \textbf{0.021} & 0.000 & 0.006 \\
F1 & 3 looks                  & \textbf{0.024} & 0.009 & 0.018 \\
G1 & Staggered, imbalanced    & \textbf{0.024} & 0.011 & 0.028 \\
G2 & Stress ($p_v \approx 0$) & 0.000 & 0.000 & 0.000 \\
\hline
\end{tabular}
\end{table}

Table~\ref{tab:pocock_power} shows power under the Pocock boundary for all 11 alternative scenarios. OBF boundaries outperform Pocock for all three methods
because the large final-look sample sizes generate very precise test statistics,
and OBF concentrates spending at the final look. Nevertheless, the relative
ordering among methods is preserved: SPT-Boot dominates Wald and is competitive
with Score throughout.

\begin{table}[!htbp]
\centering
\footnotesize
\caption{Empirical power under Pocock boundaries ($5{,}000$ replications). Bold indicates the highest power in each row. Monte Carlo SE $\leq 0.0071$ ($\sqrt{\hat{p}(1-\hat{p})/5000}$, maximised at $\hat{p} = 0.5$).}
\label{tab:pocock_power}
\begin{tabular}{llccc}
\hline
Scenario & Key feature & SPT-Boot & Wald & Score \\
\hline
E1 & $\delta = 0.05$           & \textbf{0.052} & 0.035 & 0.045 \\
E2 & $\delta = 0.10$           & \textbf{0.105} & 0.079 & 0.096 \\
E3 & $\delta = 0.15$           & \textbf{0.187} & 0.145 & 0.177 \\
E4 & 2:1, $\delta = 0.10$     & \textbf{0.142} & 0.132 & 0.141 \\
E5 & 3:1, $\delta = 0.10$     & 0.163 & 0.166 & \textbf{0.170} \\
E6 & Rare, $\delta = 0.10$    & \textbf{0.064} & 0.025 & 0.051 \\
E7 & $\mathrm{VE}_0=0.70$, $\delta=0.10$ & \textbf{0.157} & 0.084 & 0.135 \\
F2 & 3 looks, $\delta = 0.10$ & \textbf{0.068} & 0.034 & 0.057 \\
G3 & Staggered, $\delta=0.10$ & 0.056 & 0.022 & \textbf{0.063} \\
H1 & $n_0=500$, $\delta=0.20$ & \textbf{0.692} & 0.676 & 0.685 \\
H2 & $\delta = 0.30$          & \textbf{0.701} & 0.645 & 0.692 \\
\hline
\end{tabular}
\end{table}

In summary, the choice between OBF and Pocock boundaries does not affect the
relative performance of the methods. The SPT-Boot maintains valid Type~I
error control under both boundary families, while the asymptotic methods
(particularly Wald) can become excessively conservative under Pocock boundaries
in small-sample or rare-event settings.

\section{Full Power Results}
\label{app:power}

\begin{figure}[!htbp]
\centering
\includegraphics[width=\textwidth]{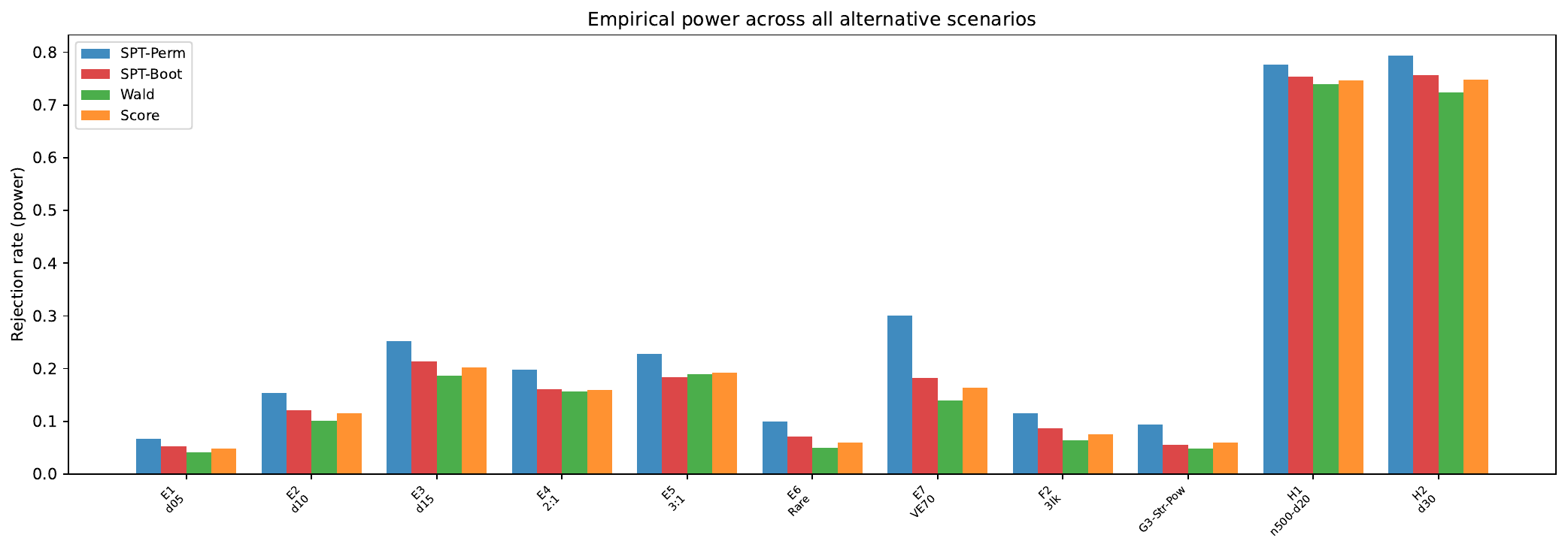}
\caption{Empirical power across all 11 alternative scenarios ($5{,}000$ replications). Blue: SPT-Perm; red: SPT-Boot; green: Wald $Z$-test; orange: Rao score test. Monte Carlo SE $\leq 0.0071$ ($\sqrt{\hat{p}(1-\hat{p})/5000}$, maximised at $\hat{p} = 0.5$).}
\label{fig:power_all}
\end{figure}

Figure~\ref{fig:power_all} displays the empirical power for all 11 alternative scenarios side-by-side. The SPT-Perm (blue) achieves the highest raw rejection rates throughout, but its advantage is partly attributable to the inflated Type~I error documented in the main-text Table~2. The SPT-Boot (red) consistently outperforms the Wald test (green) and is competitive with or superior to the score test (orange) in most scenarios.

Table~\ref{tab:powercurve} reports the numerical values underlying the baseline power curve of main-text Figure~1(c): empirical power at the balanced design ($\VE_0 = 0.5$, $p_c = 0.10$, $n_0 = 200$, two-look OBF) as the alternative distance $\delta = \VE_{\mathrm{true}} - \VE_0$ increases from $0.05$ to $0.40$. The SPT-Boot exceeds the Wald and score tests at every $\delta$, surpasses $80\%$ power by $\delta \approx 0.33$, and reaches $0.978$ at $\delta = 0.40$, confirming that the near-boundary scenarios emphasised in the main text are deliberately stringent rather than indicative of a general power deficiency.

\begin{table}[!htbp]
\centering
\footnotesize
\caption{Baseline power curve: empirical power versus the alternative distance $\delta$ ($\VE_0 = 0.5$, $p_c = 0.10$, balanced, $n_0 = 200$, two-look OBF; $5{,}000$ replications, $B = 5{,}000$). Bold indicates the highest power among bootstrap-calibrated methods with near-nominal Type~I error at this baseline design; SPT-Perm is shown for reference. MC SE $\leq 0.007$.}
\label{tab:powercurve}
\begin{tabular}{lcccccccc}
\hline
$\delta$ & 0.05 & 0.10 & 0.15 & 0.20 & 0.25 & 0.30 & 0.35 & 0.40 \\
\hline
SPT-Boot  & 0.053 & 0.115 & 0.202 & 0.370 & 0.544 & 0.747 & 0.901 & 0.978 \\
SPT-Perm  & 0.067 & 0.139 & 0.245 & 0.406 & 0.602 & 0.790 & 0.924 & 0.986 \\
SPT-NPBoot& \textbf{0.060} & \textbf{0.125} & \textbf{0.222} & \textbf{0.380} & \textbf{0.572} & \textbf{0.782} & \textbf{0.924} & \textbf{0.985} \\
Wald      & 0.042 & 0.095 & 0.180 & 0.324 & 0.509 & 0.715 & 0.886 & 0.973 \\
Score     & 0.050 & 0.105 & 0.193 & 0.347 & 0.536 & 0.738 & 0.899 & 0.977 \\
\hline
\end{tabular}
\end{table}

\subsection{Size-adjusted power}
\label{app:sizeadj}

The four tests do not share a common achieved size---the SPT-Perm is liberal, the Wald and score tests are conservative, and the SPT-Boot is near-nominal---so the raw power comparisons of Tables~2--4 partly confound power with size. To separate the two, we recalibrate every test to \emph{exactly} $\alpha = 0.025$ using its own null distribution and then measure power under the alternative. We place all statistics on a common OBF scale: for the SPT family the evidence statistic is $S = \max_k\{T_k\sqrt{t_k}\}$, and for the Wald and score tests it is $\max_k\{Z_{\cdot,k}\sqrt{t_k}\}$. A crucial simplification is that the SPT-Boot, SPT-Perm and SPT-NPBoot share the \emph{same} statistic $S$; they differ only in the resampling reference used to calibrate it. Hence, size-adjusted, the entire SPT family collapses to a single curve, and any raw-power differences among the three are attributable entirely to differences in achieved size. For each method we take the $97.5$th percentile of $S$ under the boundary null as the critical value and report the rejection rate under the alternative ($20{,}000$ Monte Carlo replications per cell).

\begin{table}[!htbp]
\centering
\footnotesize
\caption{Size-adjusted power: each statistic is calibrated to exactly $\alpha = 0.025$ against its own null distribution, then evaluated under the alternative ($20{,}000$ replications, two-look OBF). The ``SPT'' column applies to SPT-Boot, SPT-Perm, and SPT-NPBoot, which share the statistic $S$. Bold indicates the largest entry in each row; differences below the MC SE should not be overinterpreted. MC SE $\leq 0.004$.}
\label{tab:sizeadj}
\begin{tabular}{lccc}
\hline
Scenario ($\VE_0$, $p_c$, $n_0$, $\delta$) & SPT & Wald & Score \\
\hline
Baseline ($0.5$, $0.10$, $200$, $0.10$)       & 0.106 & 0.109 & \textbf{0.110} \\
Rare events ($0.5$, $0.05$, $200$, $0.10$)    & 0.068 & \textbf{0.071} & 0.070 \\
High threshold ($0.7$, $0.10$, $200$, $0.10$) & 0.170 & 0.171 & \textbf{0.176} \\
High threshold ($0.7$, $0.10$, $100$, $0.10$) & 0.097 & 0.093 & \textbf{0.103} \\
Larger effect ($0.5$, $0.10$, $200$, $0.30$)  & \textbf{0.756} & 0.755 & \textbf{0.756} \\
Small sample ($0.5$, $0.10$, $50$, $0.30$)    & \textbf{0.243} & 0.152 & 0.212 \\
Small sample ($0.5$, $0.10$, $25$, $0.30$)    & 0.083 & 0.068 & \textbf{0.092} \\
\hline
\end{tabular}
\end{table}

Table~\ref{tab:sizeadj} delivers two messages. First, in moderate-to-large samples the three statistics have \emph{essentially identical} size-adjusted power (e.g.\ $0.106$, $0.109$, $0.110$ at the baseline). The raw-power gaps reported in the main text are therefore almost entirely a size artefact: the SPT-Boot appears more powerful than the Wald and score tests in raw terms because it attains the nominal $0.025$ while they sit below it and leave part of their $\alpha$ unspent. It is not that the studentized boundary-null statistic is intrinsically more powerful at a common size. Second, in small samples a genuine efficiency gap does open up against the Wald test (size-adjusted power $0.243$ versus $0.152$ at $n_0 = 50$), because the Wald log-risk-ratio statistic is unstable when events are sparse; the score statistic remains close to the SPT statistic throughout. Since a real group-sequential trial must use the pre-specified nominal cutoff rather than an oracle size-adjusted one, the SPT-Boot's calibration advantage is a real and usable gain, but it should be understood as an advantage of calibration rather than of intrinsic efficiency, except in the small-sample and rare-event corner.

\section{Sample-Size Sensitivity at High Efficacy Thresholds}
\label{app:highve}

The main-text simulation (Table~2) includes high-$\VE_0$ scenarios
at a single sample size ($n_0 = 200$). To characterize how performance varies
with sample size in the challenging high-threshold regime, we repeat the
main-text sample-size sweep at $\VE_0 = 0.70$ ($q = 0.30$)
and $\VE_0 = 0.80$ ($q = 0.20$), with $p_c = 0.10$, balanced allocation,
two-look OBF design, and $N_{\mathrm{sim}} = 5{,}000$, $B = 5{,}000$.
We use $\delta = 0.10$ for the power comparison because VE is bounded above by~$1$, so large departures (e.g., $\delta = 0.30$ at $\VE_0 = 0.80$) are infeasible.

\begin{table}[!htbp]
\centering
\footnotesize
\caption{Empirical Type~I error and power ($\delta = 0.10$) at $\VE_0 = 0.70$ as a function of $n_0$ ($5{,}000$ replications, $B = 5{,}000$). Bold indicates near-nominal Type~I error in the top panel or the highest power among non-liberal methods in the bottom panel. MC SE $\approx 0.002$.}
\label{tab:highve70}
\begin{tabular}{lcccc}
\hline
$n_0$ & SPT-Boot & SPT-Perm & Wald & Score \\
\hline
\multicolumn{5}{l}{\textit{Type~I error (nominal $\alpha = 0.025$)}} \\
\hline
25  & 0.005 & 0.085 & 0.000 & 0.001 \\
50  & \textbf{0.023} & 0.095 & 0.000 & 0.009 \\
75  & 0.019 & 0.093 & 0.000 & 0.010 \\
100 & \textbf{0.024} & 0.081 & 0.005 & 0.014 \\
150 & \textbf{0.023} & 0.054 & 0.009 & 0.015 \\
200 & \textbf{0.023} & 0.050 & 0.014 & 0.018 \\
500 & \textbf{0.023} & 0.036 & 0.018 & 0.020 \\
\hline
\multicolumn{5}{l}{\textit{Power ($\delta = 0.10$)}} \\
\hline
25  & \textbf{0.009} & 0.144 & 0.000 & 0.001 \\
50  & \textbf{0.067} & 0.208 & 0.000 & 0.024 \\
75  & \textbf{0.080} & 0.236 & 0.002 & 0.053 \\
100 & \textbf{0.101} & 0.244 & 0.019 & 0.073 \\
150 & \textbf{0.135} & 0.254 & 0.076 & 0.115 \\
200 & \textbf{0.172} & 0.286 & 0.135 & 0.157 \\
500 & \textbf{0.405} & 0.491 & 0.379 & 0.390 \\
\hline
\end{tabular}
\end{table}

\begin{table}[!htbp]
\centering
\footnotesize
\caption{Empirical Type~I error and power ($\delta = 0.10$) at $\VE_0 = 0.80$ as a function of $n_0$ ($5{,}000$ replications, $B = 5{,}000$). Bold indicates near-nominal Type~I error in the top panel or the highest power among non-liberal methods in the bottom panel. MC SE $\approx 0.002$.}
\label{tab:highve80}
\begin{tabular}{lcccc}
\hline
$n_0$ & SPT-Boot & SPT-Perm & Wald & Score \\
\hline
\multicolumn{5}{l}{\textit{Type~I error (nominal $\alpha = 0.025$)}} \\
\hline
25  & 0.000 & 0.148 & 0.000 & 0.000 \\
50  & 0.012 & 0.183 & 0.000 & 0.001 \\
75  & \textbf{0.026} & 0.168 & 0.000 & 0.006 \\
100 & 0.020 & 0.146 & 0.000 & 0.010 \\
150 & \textbf{0.024} & 0.085 & 0.002 & 0.014 \\
200 & \textbf{0.024} & 0.068 & 0.008 & 0.015 \\
500 & 0.020 & 0.043 & 0.014 & 0.015 \\
\hline
\multicolumn{5}{l}{\textit{Power ($\delta = 0.10$)}} \\
\hline
25  & \textbf{0.000} & 0.251 & 0.000 & 0.000 \\
50  & \textbf{0.033} & 0.409 & 0.000 & 0.002 \\
75  & \textbf{0.122} & 0.413 & 0.000 & 0.025 \\
100 & \textbf{0.142} & 0.460 & 0.000 & 0.081 \\
150 & \textbf{0.193} & 0.436 & 0.023 & 0.155 \\
200 & \textbf{0.244} & 0.468 & 0.136 & 0.223 \\
500 & \textbf{0.623} & 0.744 & 0.581 & 0.599 \\
\hline
\end{tabular}
\end{table}

Tables~\ref{tab:highve70} and~\ref{tab:highve80} reveal that SPT-Perm
inflation is far more severe at high thresholds than the main-text results
suggest. At $\VE_0 = 0.80$ with $n_0 = 50$, the SPT-Perm rejects under
the null at rate $0.183$, over seven times the nominal $0.025$, while
the SPT-Boot achieves $0.012$. Even at $n_0 = 500$, the SPT-Perm remains
inflated ($0.043$). By contrast, the SPT-Boot stabilizes near the nominal
level by $n_0 \geq 75$ at both thresholds. The Wald test is extremely
conservative at high thresholds (rejection rate $0.000$ for $n_0 \leq 100$
at $\VE_0 = 0.80$), and the score test, while better calibrated than Wald,
still under-rejects at small sample sizes. These results strongly reinforce
the case for bootstrap calibration in the high-threshold regime.

\section{Sensitivity to the Number of Bootstrap Resamples}
\label{app:Bsens}

We investigate the sensitivity of SPT-Boot's Type~I error to the number of
bootstrap resamples~$B$. Using the baseline scenario ($\VE_0 = 0.50$,
$p_c = 0.10$, balanced, $n_0 = 200$, two-look OBF), we vary $B$ from $500$
to $10{,}000$ with $N_{\mathrm{sim}} = 5{,}000$ replications per setting.

\begin{table}[!htbp]
\centering
\caption{Empirical Type~I error of SPT-Boot as a function of $B$ ($N_{\mathrm{sim}} = 5{,}000$, baseline scenario). Bold indicates exact nominal Type~I error. MC SE $\approx 0.002$.}
\label{tab:Bsens}
\begin{tabular}{rcc}
\hline
$B$ & Type~I error & Time (sec) \\
\hline
500   & \textbf{0.025} & 1.9 \\
1{,}000  & 0.024 & 2.9 \\
2{,}000  & 0.024 & 4.9 \\
5{,}000  & 0.024 & 10.4 \\
10{,}000 & \textbf{0.025} & 19.8 \\
\hline
\end{tabular}
\end{table}

Table~\ref{tab:Bsens} shows that Type~I error is remarkably stable across
all values of~$B$, ranging from $0.024$ to $0.025$. Even $B = 500$ provides
adequate calibration, though $B = 5{,}000$ is recommended for production use
to reduce Monte Carlo variability in individual $p$-values. Computation time
scales linearly in~$B$, with the full $5{,}000$-replicate Monte Carlo simulation at $B = 5{,}000$ completing in approximately
$10$~seconds on a standard workstation.

\section{Graphical Summaries of Main-Text Tables}
\label{app:figures}

This appendix collects graphical versions of three main-text tables. The information is identical to that in the corresponding tables; the figures are provided as visual aids for readers who prefer them.

\begin{figure}[!htbp]
\centering
\includegraphics[width=\textwidth]{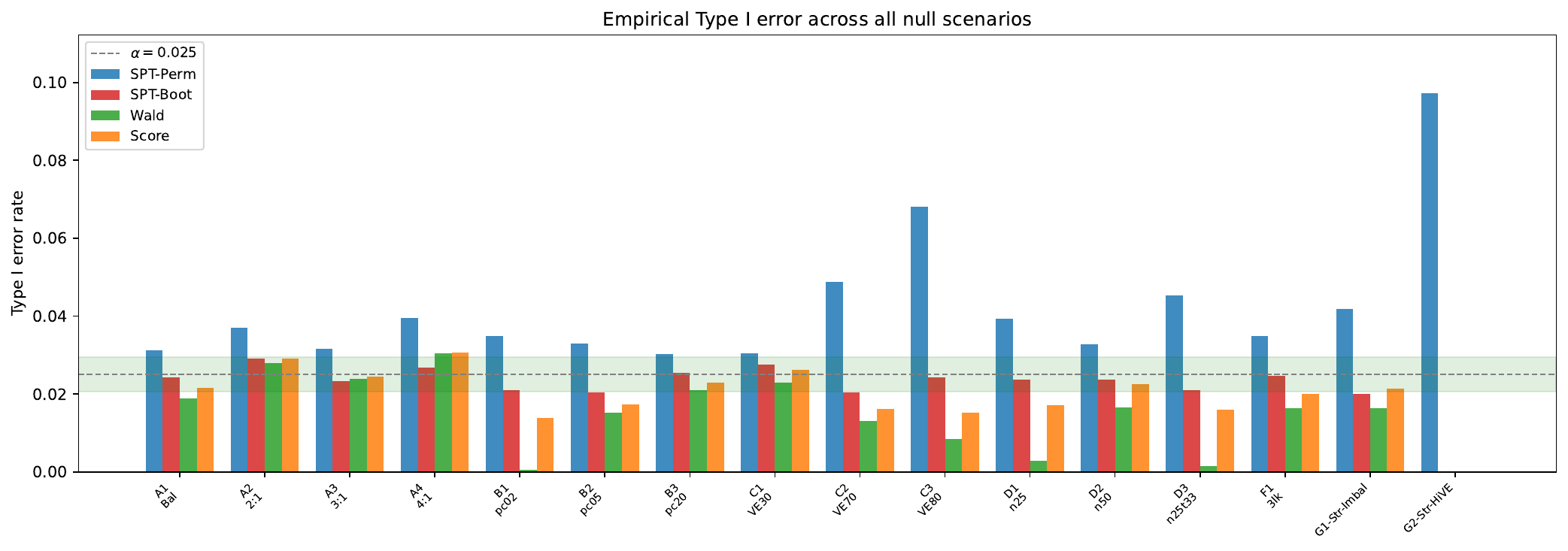}
\caption{Empirical Type~I error rates across all 16 null scenarios ($5{,}000$ replications). Blue: SPT-Perm; red: SPT-Boot; green: Wald $Z$-test; orange: Rao score test. Dashed line: nominal $\alpha = 0.025$. Green band: $0.025 \pm 2\,\mathrm{SE} = [0.021, 0.029]$ (Monte Carlo SE $\approx 0.0022$); SPT-Boot values lie within $\pm 3\,\mathrm{SE}$ of nominal. Graphical version of main-text Table~2.}
\label{fig:type1_all}
\end{figure}

\begin{figure}[!htbp]
\centering
\includegraphics[width=0.85\textwidth]{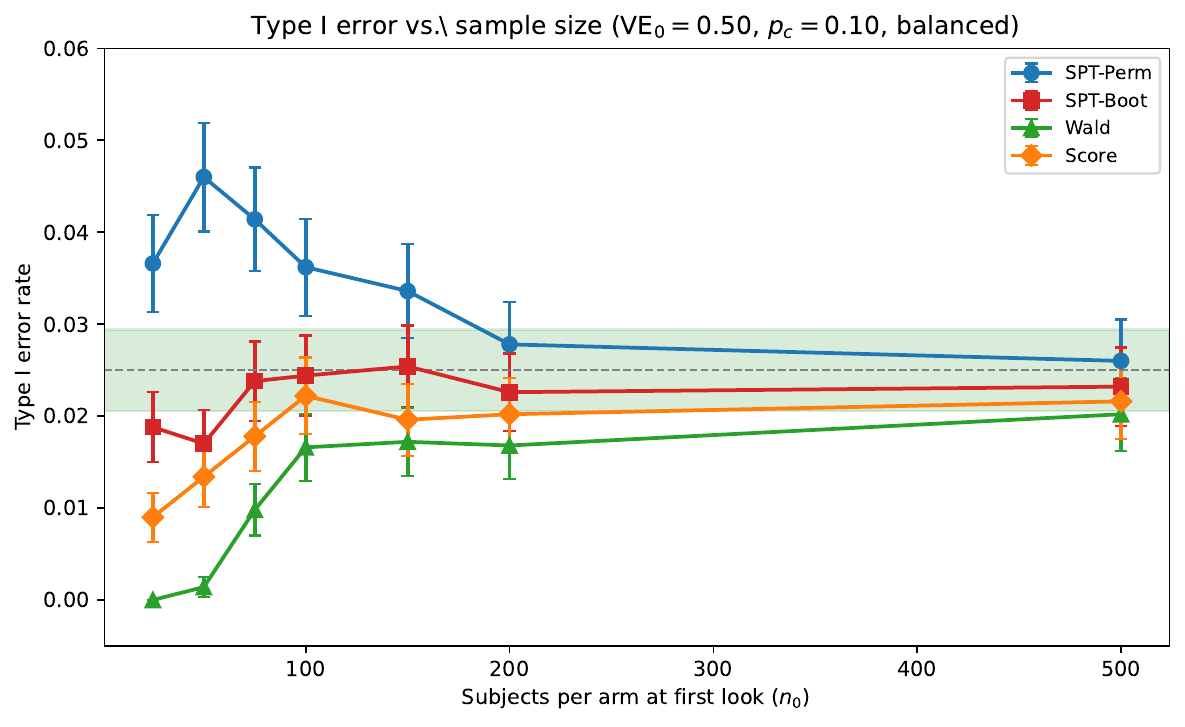}
\caption{Empirical Type~I error as a function of $n_0$ ($\VE_0 = 0.50$, $p_c = 0.10$, balanced, two-look OBF-shaped). Error bars: $95\%$ Monte Carlo confidence intervals ($5{,}000$ replications, $5{,}000$ paths per replicate; Monte Carlo SE $\leq 0.0030$). Graphical version of the top panel of main-text Table~4.}
\label{fig:type1_vsn}
\end{figure}

\begin{figure}[!htbp]
\centering
\includegraphics[width=0.85\textwidth]{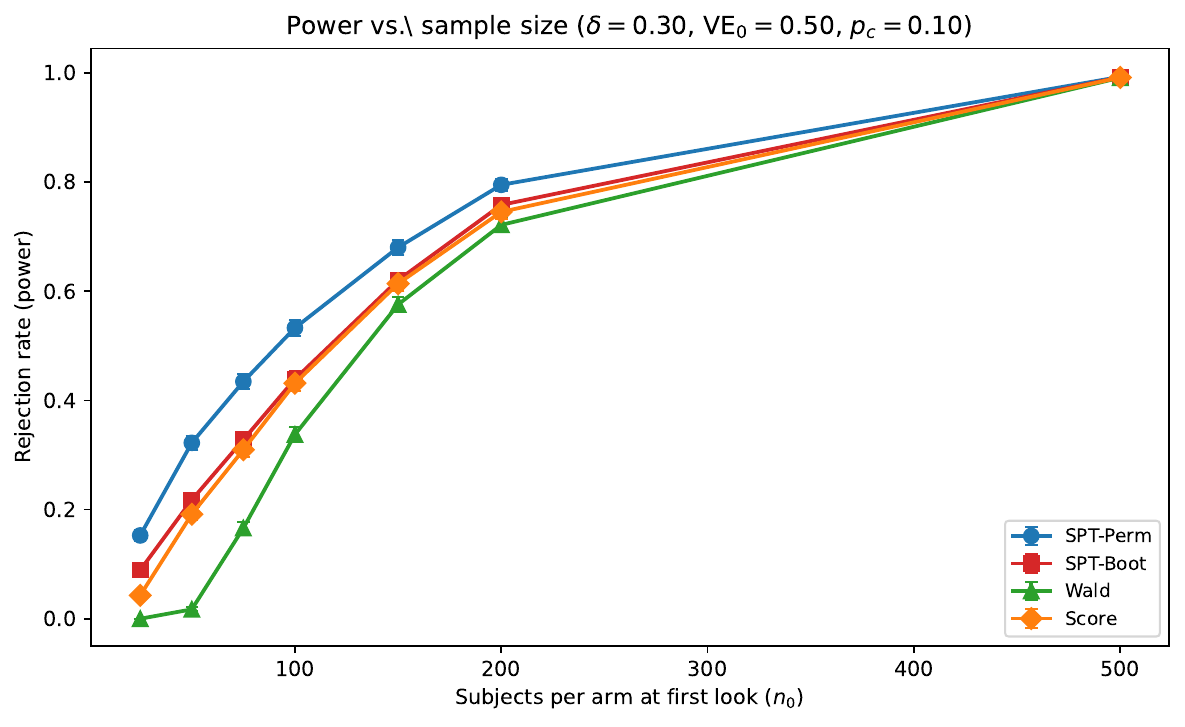}
\caption{Empirical power as a function of $n_0$ ($\VE_0 = 0.50$, $p_c = 0.10$, $\VE_{\mathrm{true}} = 0.80$, balanced, two-look OBF). Error bars: $95\%$ Monte Carlo confidence intervals (Monte Carlo SE $\leq 0.0071$). Graphical version of the bottom panel of main-text Table~4.}
\label{fig:power_vsn}
\end{figure}

Figure~\ref{fig:type1_all} is a dot-chart counterpart to main-text Table~2 (empirical Type~I error across all 16 null scenarios). Figures~\ref{fig:type1_vsn} and~\ref{fig:power_vsn} are line-chart counterparts to the top and bottom panels of main-text Table~4 (Type~I error and power as functions of $n_0$, the per-arm cumulative size at the first look).

\section{The Non-Parametric Bootstrap}
\label{app:npboot}

\subsection{Method}

The parametric bootstrap described in the main paper and written explicitly in Algorithm~\ref{alg:boot} draws each arm from a Bernoulli law whose single parameter ($\hat{p}_c$ for the control arm, $q\hat{p}_c$ for the vaccine arm) fixes both its null mean and its variance. The non-parametric bootstrap (SPT-NPBoot) instead resamples within each arm from its \emph{own} empirical distribution of transformed observations, recentred so that the two arms share the common null mean $\hat{p}_c$. Let $\bar{U} = n_v^{-1}\sum_i U_i$ and $\bar{V} = n_c^{-1}\sum_j V_j$ be the transformed-arm means and $\hat{p}_c = (\sum_i X_i + \sum_j Y_j)/(q n_v + n_c)$ the constrained null mean of equation~\eqref{eq:mle}. Define the recentred values
\[
\tilde{U}_i = U_i - \bar{U} + \hat{p}_c, \qquad \tilde{V}_j = V_j - \bar{V} + \hat{p}_c,
\]
which satisfy $\overline{\tilde{U}} = \overline{\tilde{V}} = \hat{p}_c$ (imposing the boundary null on the means) while leaving each arm's empirical variance unchanged. A bootstrap path draws, stage by stage and independently, $n_{v,k}^{\mathrm{stage}}$ values with replacement from $\{\tilde{U}_i\}$ and $n_{c,k}^{\mathrm{stage}}$ from $\{\tilde{V}_j\}$, forms the cumulative studentized $T_{b,k}^*$ and the pathwise summary $S_b^* = \max_k\{T_{b,k}^*\sqrt{t_k}\}$, and computes the same Monte Carlo $p$-value as the parametric bootstrap. Because each recentred arm is a two-point set, $\{u_{\mathrm{lo}}, u_{\mathrm{hi}}\}$ (resp.\ $\{v_{\mathrm{lo}}, v_{\mathrm{hi}}\}$), a stage resample reduces to a single binomial draw of the number of high values, so the procedure is as fast as the parametric bootstrap. Single- and joint multi-look consistency follow from the argument of Appendix~\ref{app:proofs} (proofs of Theorems~\ref{thm:single_boot}--\ref{thm:joint_boot}) with the empirical arm variances $\widehat{\sigma}_U^2, \widehat{\sigma}_V^2$ in place of the Bernoulli-model variances $\sigma_{U,*}^2, \sigma_{V,*}^2$; both pairs converge to the same boundary-null limits $\sigma_U^2, \sigma_V^2$ under $H_0$, so the SPT-NPBoot is asymptotically valid under the same conditions.

\subsection{Comparison with the parametric bootstrap}

Tables~\ref{tab:np_type1} and~\ref{tab:np_power} compare the two bootstraps across the $27$ main-text scenarios, with the permutation SPT shown for reference. Away from the sparse-event boundary the two bootstraps are very close: across the balanced, imbalanced, moderate-event, and three-look null scenarios the SPT-NPBoot Type~I error stays within $0.003$ of the parametric value. The non-parametric bootstrap is, however, markedly less robust when an arm carries few or no events: its empirical variance is then estimated from a handful of points, the recentred resample is unstable, and the Type~I error inflates---to $0.058$ at $p_c = 0.02$ (B1), to $0.034$--$0.042$ in the small-sample and stringent-threshold cells (C3, D1, D3, G1), and catastrophically to $0.407$ in the degenerate stress scenario G2, where the parametric bootstrap (correctly) reports $0.000$. Its apparent power edge over the parametric bootstrap (Table~\ref{tab:np_power}) is a few percentage points and tracks this liberal size rather than a genuine efficiency gain. We therefore retain the parametric bootstrap as the default throughout the paper and recommend the non-parametric variant only as a robustness check in regimes where events are not rare.

\begin{table}[!htbp]
\centering
\footnotesize
\caption{Empirical Type~I error ($\alpha = 0.025$): parametric versus non-parametric bootstrap, with the permutation SPT for reference ($5{,}000$ replications, $B = 5{,}000$). Bold indicates the value closest to the nominal level, with ties bolded. MC SE $\approx 0.002$. $^\dagger$G2 is a degenerate boundary case (expected vaccine-arm events $\approx 0.8$).}
\label{tab:np_type1}
\begin{tabular}{llccc}
\hline
Scenario & Key feature & SPT-Boot & SPT-NPBoot & SPT-Perm \\
\hline
A1 & Balanced               & \textbf{0.024} & \textbf{0.026} & 0.031 \\
A2 & 2:1 allocation         & 0.029 & \textbf{0.027} & 0.037 \\
A3 & 3:1 allocation         & \textbf{0.023} & 0.030 & 0.032 \\
A4 & 4:1 allocation         & \textbf{0.027} & \textbf{0.027} & 0.040 \\
B1 & $p_c = 0.02$           & \textbf{0.021} & 0.058 & 0.035 \\
B2 & $p_c = 0.05$           & \textbf{0.020} & 0.032 & 0.033 \\
B3 & $p_c = 0.20$           & \textbf{0.025} & 0.026 & 0.030 \\
C1 & $\VE_0 = 0.30$         & 0.028 & \textbf{0.027} & 0.030 \\
C2 & $\VE_0 = 0.70$         & 0.020 & \textbf{0.024} & 0.049 \\
C3 & $\VE_0 = 0.80$         & \textbf{0.024} & 0.038 & 0.068 \\
D1 & $n_0 = 25$             & \textbf{0.024} & 0.034 & 0.039 \\
D2 & $n_0 = 50$             & \textbf{0.024} & 0.030 & 0.033 \\
D3 & $n_0 = 25$, early      & \textbf{0.021} & 0.042 & 0.045 \\
F1 & Three-look             & \textbf{0.025} & 0.028 & 0.035 \\
G1 & Stress: imbalance      & \textbf{0.020} & 0.035 & 0.042 \\
G2$^\dagger$ & Stress: high VE & 0.000 & 0.407 & 0.097 \\
\hline
\end{tabular}
\end{table}

\begin{table}[!htbp]
\centering
\footnotesize
\caption{Empirical power: parametric versus non-parametric bootstrap, with the permutation SPT for reference ($5{,}000$ replications, $B = 5{,}000$). Bold indicates the higher power among bootstrap calibrations that remain near-nominal in the paired null setting; SPT-Perm is shown for reference. Monte Carlo SE $\leq 0.0071$ ($\sqrt{\hat{p}(1-\hat{p})/5000}$, maximised at $\hat{p} = 0.5$).}
\label{tab:np_power}
\begin{tabular}{llccc}
\hline
Scenario & Key feature & SPT-Boot & SPT-NPBoot & SPT-Perm \\
\hline
E1 & $\delta = 0.05$              & 0.052 & \textbf{0.057} & 0.067 \\
E2 & $\delta = 0.10$              & 0.122 & \textbf{0.125} & 0.154 \\
E3 & $\delta = 0.15$              & 0.214 & \textbf{0.223} & 0.252 \\
E4 & 2:1, $\delta = 0.10$         & 0.160 & \textbf{0.163} & 0.197 \\
E5 & 3:1, $\delta = 0.10$         & \textbf{0.184} & 0.192 & 0.229 \\
E6 & Rare, $\delta = 0.10$        & \textbf{0.071} & 0.098 & 0.100 \\
E7 & $\VE_0 = 0.70$, $\delta=0.10$& 0.183 & \textbf{0.191} & 0.301 \\
F2 & Three-look, $\delta = 0.10$  & 0.087 & \textbf{0.105} & 0.115 \\
G3 & Stress, $\delta = 0.10$      & \textbf{0.055} & 0.068 & 0.094 \\
H1 & $n_0 = 500$, $\delta = 0.20$ & \textbf{0.753} & 0.747 & 0.777 \\
H2 & $\delta = 0.30$             & 0.757 & \textbf{0.789} & 0.793 \\
\hline
\end{tabular}
\end{table}

\section{Construction of the Wald and Score Tests}
\label{app:waldscore}

The Wald and Rao score $Z$-statistics used in the simulation study (Section~\ref{sec:simulation}) are defined here for completeness; both are monitored against O'Brien--Fleming boundaries calibrated by Brownian-motion simulation under the Lan--DeMets spending function, whereas the SPT-Perm and SPT-Boot use the resampled distribution of $S$.

The Wald $Z$-statistic at look~$k$ is
\[
Z_{\mathrm{Wald},k} = \frac{\theta_0 - \hat{\theta}_k}{\sqrt{\widehat{\Var}(\hat{\theta}_k)}},
\]
where $\hat{\theta}_k = \log(\hat{p}_{v,k}/\hat{p}_{c,k})$, $\theta_0 = \log q$, and the variance is the delta-method estimate of the log risk ratio, $\widehat{\Var}(\hat{\theta}_k) = (1-\hat{p}_{v,k})/(n_{v,k}\hat{p}_{v,k}) + (1-\hat{p}_{c,k})/(n_{c,k}\hat{p}_{c,k})$.

The Rao score test reparametrizes the model in terms of $\theta = \log(p_v/p_c)$ and $p_c$, so the null becomes $\theta = \theta_0 = \log q$. Let $\hat{p}_c^{\mathrm{ex}}$ be the exact constrained MLE under $H_0$ (Newton--Raphson on the Bernoulli score equation) and $\hat{p}_v = q\hat{p}_c^{\mathrm{ex}}$. Since $\partial p_v/\partial\theta = p_v$ under $p_v = p_c e^\theta$, the score for $\theta$ at $(\theta_0, \hat{p}_c^{\mathrm{ex}})$ is
\[
U_\theta = \sum_{i=1}^{n_v} X_i - \frac{\hat{p}_v(n_v - \sum_i X_i)}{1 - \hat{p}_v},
\]
and the efficient information, profiling out $p_c$, is
\[
I_{\mathrm{eff}} = I_{\theta\theta} - \frac{I_{\theta p}^2}{I_{pp}}, \quad
I_{\theta\theta} = \frac{n_v \hat{p}_v}{1 - \hat{p}_v}, \quad
I_{\theta p} = \frac{n_v \hat{p}_v}{\hat{p}_c^{\mathrm{ex}}(1 - \hat{p}_v)}, \quad
I_{pp} = \frac{n_v \hat{p}_v}{(\hat{p}_c^{\mathrm{ex}})^2(1 - \hat{p}_v)} + \frac{n_c}{\hat{p}_c^{\mathrm{ex}}(1 - \hat{p}_c^{\mathrm{ex}})}.
\]
The score $Z$-statistic at look~$k$ is $Z_{\mathrm{Score},k} = -U_{\theta,k}/\sqrt{I_{\mathrm{eff},k}}$, positive when $\widehat{\VE} > \VE_0$ and evaluated using cumulative data through look~$k$.

\clearpage
\section{Pathwise Resampling Algorithms}
\label{app:algorithms}

This appendix records the two resampling procedures used in the main paper. Both procedures use the same observed statistic
\[
S_{\mathrm{obs}} = \max_{k=1,\ldots,K}\{T_k\sqrt{t_k}\},
\]
where $T_k$ is the cumulative studentized statistic in equation~\eqref{eq:T_k}. They differ only in how the null reference trajectories are generated.

\refstepcounter{algorithm}
\subsection*{Algorithm \thealgorithm: Bootstrap-Calibrated Pathwise Test\label{alg:boot}}

\begin{center}
\fbox{\begin{minipage}{0.92\textwidth}
\setstretch{1.05}
\textbf{Input:} Stage data $\{(\mathbf{X}_k, \mathbf{Y}_k)\}_{k=1}^K$, information fractions $\{t_k\}$, $q = 1 - \VE_0$, significance level $\alpha$, number of bootstrap paths~$B$.

\textbf{Output:} Decision: reject or fail to reject $H_0$.

\begin{enumerate}\setlength{\itemsep}{3pt}
\item \textbf{Estimate nuisance parameter.} Compute the approximate constrained MLE
\[
\hat{p}_c = \frac{\sum_i X_i + \sum_j Y_j}{q\,n_v + n_c}
\]
from equation~\eqref{eq:mle} and project to $[0,\min(1,1/q)]$ so that $q\hat{p}_c,\hat{p}_c \in [0,1]$.

\item \textbf{Compute observed summary statistic.} For $k = 1, \ldots, K$, compute $T_k$ from equation~\eqref{eq:T_k} using $U_i = X_i/q$ and $V_j = Y_j$ through look~$k$, and form
\[
S_{\mathrm{obs}} = \max_k\{T_k\sqrt{t_k}\}.
\]

\item \textbf{Generate $B$ bootstrap paths under $H_0$.} For $b = 1, \ldots, B$:
\begin{enumerate}\setlength{\itemsep}{2pt}
\item[(a)] For each stage $k = 1, \ldots, K$ independently, draw
\[
X_{b,k}^* \sim \mathrm{Binomial}(n_{v,k}^{\mathrm{stage}}, q\hat{p}_c), \qquad
Y_{b,k}^* \sim \mathrm{Binomial}(n_{c,k}^{\mathrm{stage}}, \hat{p}_c).
\]
\item[(b)] Compute cumulative $T_{b,k}^*$ for each look~$k$ using the bootstrap data.
\item[(c)] Set $S_b^* = \max_k\{T_{b,k}^*\sqrt{t_k}\}$.
\end{enumerate}

\item \textbf{Bootstrap $p$-value.}
\[
\hat{p} = \frac{1 + \#\{b: S_b^* \geq S_{\mathrm{obs}}\}}{B + 1}.
\]

\item \textbf{Decision.} Reject $H_0$ if $\hat{p} \leq \alpha$.
\end{enumerate}
\end{minipage}}
\end{center}

\clearpage
\refstepcounter{algorithm}
\subsection*{Algorithm \thealgorithm: Permutation-Calibrated Pathwise Test (SPT)\label{alg:perm}}

\begin{center}
\fbox{\begin{minipage}{0.92\textwidth}
\setstretch{1.05}
\textbf{Input:} Stage data $\{(\mathbf{X}_k, \mathbf{Y}_k)\}_{k=1}^K$, information fractions $\{t_k\}$, $q = 1 - \VE_0$, significance level $\alpha$, number of permutation paths~$B$.

\textbf{Output:} Decision: reject or fail to reject $H_0$.

\begin{enumerate}\setlength{\itemsep}{3pt}
\item \textbf{Transform observations.} Form $U_i = X_i/q$ and $V_j = Y_j$ for each subject.

\item \textbf{Compute observed summary statistic.} For $k = 1, \ldots, K$, compute $T_k$ from equation~\eqref{eq:T_k} using cumulative transformed data through look~$k$, and form
\[
S_{\mathrm{obs}} = \max_k\{T_k\sqrt{t_k}\}.
\]

\item \textbf{Generate $B$ permutation paths.} For $b = 1, \ldots, B$:
\begin{enumerate}\setlength{\itemsep}{2pt}
\item[(a)] For each stage $k = 1, \ldots, K$ independently, uniformly permute the labels of the combined stage-$k$ transformed observations
\[
\{U_i: i \in \text{stage } k\} \cup \{V_j: j \in \text{stage } k\},
\]
reassigning $n_{v,k}^{\mathrm{stage}}$ observations to the vaccine arm and $n_{c,k}^{\mathrm{stage}}$ observations to the control arm.
\item[(b)] Compute cumulative $T_{b,k}^*$ for each look~$k$ from the permuted data.
\item[(c)] Set $S_b^* = \max_k\{T_{b,k}^*\sqrt{t_k}\}$.
\end{enumerate}

\item \textbf{Permutation $p$-value.}
\[
\hat{p} = \frac{1 + \#\{b: S_b^* \geq S_{\mathrm{obs}}\}}{B + 1}.
\]

\item \textbf{Decision.} Reject $H_0$ if $\hat{p} \leq \alpha$.
\end{enumerate}
\end{minipage}}
\end{center}


\clearpage

\begin{thebibliography}{99}

\bibitem[Baden et~al.(2021)]{baden2021efficacy}
Baden, L.~R., El~Sahly, H.~M., Essink, B., et~al. (2021).
\newblock Efficacy and safety of the {mRNA-1273} {SARS-CoV-2} vaccine.
\newblock \emph{New England Journal of Medicine}, 384(5):403--416.

\bibitem[Beran(1988)]{beran1988prepivoting}
Beran, R. (1988).
\newblock Prepivoting test statistics: A bootstrap view of asymptotic refinements.
\newblock \emph{Journal of the American Statistical Association}, 83(403):687--697.

\bibitem[Chung and Romano(2013)]{chung2013exact}
Chung, E. and Romano, J.~P. (2013).
\newblock Exact and asymptotically robust permutation tests.
\newblock \emph{The Annals of Statistics}, 41(2):484--507.

\bibitem[Davison and Hinkley(1997)]{davison1997bootstrap}
Davison, A.~C. and Hinkley, D.~V. (1997).
\newblock \emph{Bootstrap Methods and Their Application}.
\newblock Cambridge University Press.

\bibitem[Efron(1979)]{efron1979bootstrap}
Efron, B. (1979).
\newblock Bootstrap methods: Another look at the jackknife.
\newblock \emph{The Annals of Statistics}, 7(1):1--26.

\bibitem[Farrington and Manning(1990)]{farrington1990test}
Farrington, C.~P. and Manning, G. (1990).
\newblock Test statistics and sample size formulae for comparative binomial trials with null hypothesis of non-zero risk difference or non-unity relative risk.
\newblock \emph{Statistics in Medicine}, 9(12):1447--1454.

\bibitem[Hall(1992)]{hall1992bootstrap}
Hall, P. (1992).
\newblock \emph{The Bootstrap and Edgeworth Expansion}.
\newblock Springer.

\bibitem[Halloran et~al.(2010)]{halloran2010design}
Halloran, M.~E., Longini, I.~M., and Struchiner, C.~J. (2010).
\newblock \emph{Design and Analysis of Vaccine Studies}.
\newblock Springer.

\bibitem[Janssen(1997)]{janssen1997studentized}
Janssen, A. (1997).
\newblock Studentized permutation tests for non-i.i.d.\ hypotheses and the generalized Behrens--Fisher problem.
\newblock \emph{Statistics \& Probability Letters}, 36(1):9--21.

\bibitem[Jennison and Turnbull(2000)]{jennison2000group}
Jennison, C. and Turnbull, B.~W. (2000).
\newblock \emph{Group Sequential Methods with Applications to Clinical Trials}.
\newblock Chapman \& Hall/CRC.

\bibitem[Lan and DeMets(1983)]{lan1983discrete}
Lan, K.~K.~G. and DeMets, D.~L. (1983).
\newblock Discrete sequential boundaries for clinical trials.
\newblock \emph{Biometrika}, 70(3):659--663.

\bibitem[Mehrotra et~al.(2021)]{mehrotra2021clinical}
Mehrotra, D.~V., Janes, H.~E., Fleming, T.~R., et~al. (2021).
\newblock Clinical endpoints for evaluating efficacy in {COVID-19} vaccine trials.
\newblock \emph{Annals of Internal Medicine}, 174(2):221--228.

\bibitem[Miettinen and Nurminen(1985)]{miettinen1985comparative}
Miettinen, O. and Nurminen, M. (1985).
\newblock Comparative analysis of two rates.
\newblock \emph{Statistics in Medicine}, 4(2):213--226.

\bibitem[M\"utze et~al.(2019)]{mutze2019group}
M\"utze, T., Glimm, E., Schmidli, H., and Friede, T. (2019).
\newblock Group sequential designs for negative binomial outcomes.
\newblock \emph{Statistical Methods in Medical Research}, 28(8):2326--2347.

\bibitem[O'Brien and Fleming(1979)]{obrien1979multiple}
O'Brien, P.~C. and Fleming, T.~R. (1979).
\newblock A multiple testing procedure for clinical trials.
\newblock \emph{Biometrics}, 35(3):549--556.

\bibitem[Pauly et~al.(2015)]{pauly2015asymptotic}
Pauly, M., Brunner, E., and Konietschke, F. (2015).
\newblock Asymptotic permutation tests in general factorial designs.
\newblock \emph{Journal of the Royal Statistical Society, Series B}, 77(2):461--473.

\bibitem[Pocock(1977)]{pocock1977group}
Pocock, S.~J. (1977).
\newblock Group sequential methods in the design and analysis of clinical trials.
\newblock \emph{Biometrika}, 64(2):191--199.

\bibitem[Polack et~al.(2020)]{polack2020safety}
Polack, F.~P., Thomas, S.~J., Kitchin, N., et~al. (2020).
\newblock Safety and efficacy of the {BNT162b2} {mRNA} {Covid-19} vaccine.
\newblock \emph{New England Journal of Medicine}, 383(27):2603--2615.

\bibitem[Proschan et~al.(2006)]{proschan2006statistical}
Proschan, M.~A., Lan, K.~K.~G., and Wittes, J.~T. (2006).
\newblock \emph{Statistical Monitoring of Clinical Trials: A Unified Approach}.
\newblock Springer.

\bibitem[van~der Vaart(1998)]{vaart1998asymptotic}
van~der Vaart, A.~W. (1998).
\newblock \emph{Asymptotic Statistics}.
\newblock Cambridge University Press.

\bibitem[Xu et~al.(2026)]{xu2026studentized}
Xu, L.-H., M\"utze, T., Konietschke, F., and Friede, T. (2026).
\newblock A studentized permutation test in group sequential designs.
\newblock \emph{Journal of Statistical Planning and Inference}, 245:106404.

\end{thebibliography}
\end{document}